\documentclass[sigconf,screen]{acmart}

\usepackage[utf8]{inputenc}
\AtBeginDocument{%
  }

\copyrightyear{2027}
\acmYear{2027}
\setcopyright{cc}
\setcctype{by}
\acmConference[CHI '27]{Proceedings of the 2027 CHI Conference on Human Factors in Computing Systems}{May 10--14, 2027}{Pittsburgh, PA, USA}
\acmBooktitle{Proceedings of the 2027 CHI Conference on Human Factors in Computing Systems (CHI '27), May 10--14, 2027, Pittsburgh, PA, USA}
\acmDOI{10.1145/3856830.3876479}
\acmISBN{979-8-4007-3071-9/2027/05}

\newcommand{\HumanCandidateAssessment}{human candidate assessment}
\newcommand{\HumanCandidateAssessmentTitle}{Human Candidate Assessment}
\newcommand{\CandidateAssessment}{candidate assessment}
\newcommand{\ProbeIntake}{probe intake}

\newcommand{\ProbeIntakeCap}{Probe intake}

\newcommand{\ScreeningStage}{Screening}
\newcommand{\ReviewStage}{Review}

\newcommand{\ScreeningJudgment}{Screening judgment}
\newcommand{\ScreeningJudgments}{Screening judgments}

\newcommand{\ReviewOutcome}{Review outcome}
\newcommand{\ReviewOutcomes}{Review outcomes}

\newcommand{\ReviewCorrectness}{Review correctness}

\newcommand{\CandidateSelection}{candidate selection}

\newcommand{\ListRejection}{list rejection}

\newcommand{\ListRejectionCap}{List rejection}

\newcommand{\FocusedInspection}{focused inspection}
\newcommand{\FocusedInspectionCap}{Focused inspection}
\newcommand{\FocusedInspectionTitle}{Focused Inspection}

\newcommand{\ExactTwoPersonConfirmation}{exact two-person confirmation}
\newcommand{\ExactTwoPersonConfirmationTitle}{Exact Two-Person Confirmation}
\newcommand{\ExactTwoPersonConfirmationCap}{Exact two-person confirmation}

\newcommand{\CorrectConfirmationCap}{Correct confirmation}

\newcommand{\FalseConfirmation}{false confirmation}
\newcommand{\FalseConfirmations}{false confirmations}

\newcommand{\FalseConfirmationCap}{False confirmation}

\newcommand{\JointListRejection}{joint list rejection}

\newcommand{\JointListRejectionCap}{Joint list rejection}

\newcommand{\NoConsensus}{no consensus}

\newcommand{\NoConsensusCap}{No consensus}

\newcommand{\OverviewView}{overview view}
\newcommand{\DetailView}{detail view}
\newcommand{\InViewNavigation}{in-view navigation}
\newcommand{\ContextualHelpCard}{contextual help card}
\newcommand{\InterfaceRepositoryAccess}{%
    \footnote{%
        The interface implementation is available at \url{https://doi.org/10.5281/zenodo.25383422}. The repository contains only two synthetic illustrative cases and no experimental facial material.%
    }%
}

\newcommand{\OverviewOnly}{Overview Only}

\newcommand{\OptionalFocusedInspection}{Optional Inspection}
\newcommand{\OptionalFocusedInspectionShort}{Optional}
\newcommand{\RequiredFocusedInspection}{Mandatory Inspection}

\newcommand{\ClearCase}{Clear}
\newcommand{\AmbiguousCase}{Ambiguous}
\newcommand{\AbsentFiveCase}{Absent@5}

\newcommand{\EUAIAct}{EU AI Act}

\NewDocumentCommand{\PractitionerAgency}{ s }{%
    \IfBooleanTF{#1}{%
        practitioners from the German Federal Criminal Police Office (BKA)%
    }{%
        practitioners from the \emph{German Federal Criminal Police Office} (BKA)%
    }%
}
\NewDocumentCommand{\CriminalLawScholar}{ s }{%
    \IfBooleanTF{#1}{%
        Prof. Dr. Christian Rückert%
    }{%
        \emph{Prof. Dr. Christian Rückert}\footnote{Professor of Criminal Law at the University of Bayreuth.}%
    }%
}
\newcommand{\Prolific}{Prolific}

\newcommand{\EthicsReviewBody}{%
    the Ethics Committee of the University of Bayreuth%
}
\newcommand{\EthicsApplicationNumber}{%
    26-156%
}

\newcommand{\RetinaFace}{RetinaFace}
\newcommand{\ArcFace}{ArcFace}
\newcommand{\WIDERFACE}{WIDER FACE}
\newcommand{\MSOneMVThree}{MS1MV3}
\newcommand{\VGGFaceTwo}{VGGFace2}
\newcommand{\ResNetFifty}{ResNet-50}
\newcommand{\IResNetFifty}{IResNet-50}

\newcommand{\DesignRequirements}{design requirements}

\newcommand{\DesignPrinciples}{design principles}

\begin{document}

\title{Independent but Not Uncoupled: Human Oversight of AI-Ranked Facial Recognition Candidate Lists}
\author{Jannek Maximilian Sekowski}
\email{Jannek.Sekowski@uni-bayreuth.de}
\orcid{0009-0006-3324-7837}
\affiliation{%
  \department{AI Responsibility Centre}
  \institution{University of Bayreuth}
  \city{Bayreuth}
  \country{Germany}
}

\author{Leopold Müller}
\email{Leopold.Mueller@uni-bayreuth.de}
\orcid{0009-0008-9968-8103}
\affiliation{%
  \department{AI Responsibility Centre}
  \institution{University of Bayreuth}
  \city{Bayreuth}
  \country{Germany}
}

\author{Luca Deck}
\email{Luca.Deck@uni-bayreuth.de}
\orcid{0000-0003-3773-2769}
\affiliation{%
  \department{AI Responsibility Centre}
  \institution{University of Bayreuth}
  \city{Bayreuth}
  \country{Germany}
}

\author{Daniel Buschek}
\email{Daniel.Buschek@uni-bayreuth.de}
\orcid{0000-0002-0013-715X}
\affiliation{%
  \department{Department of Computer Science}
  \institution{University of Bayreuth}
  \city{Bayreuth}
  \country{Germany}
}

\author{Niklas Kühl}
\email{kuehl@uni-bayreuth.de}
\orcid{0000-0001-6750-0876}
\affiliation{%
  \department{AI Responsibility Centre}
  \institution{University of Bayreuth}
  \city{Bayreuth}
  \country{Germany}
}

\renewcommand{\shortauthors}{J. M. Sekowski, L. Müller, L. Deck, D. Buschek, and N. Kühl}

\begin{abstract}
Retrospective facial recognition returns ranked candidate lists for human selection or rejection.
The EU AI Act requires two-person verification for high-risk biometric identifications, yet how interfaces and multi-person procedures shape oversight remains unclear.~We reconstructed a law-enforcement workflow and studied $150$ independent reviewer pairs ($N=300$), comparing a ranked-list baseline with optional or mandatory enlarged facial inspections.
Lists alone yielded reliable decisions only for obvious matches.~While enlarged inspections increased rejections and improved accuracy when the correct person was absent, mandating them risked false rejections of true matches.
The two-person requirement blocked individual errors, yet difficult cases produced stalemates and some pairs agreed on incorrect candidates.
We show that safeguards meant to protect fundamental rights become operational through concrete interfaces, but simply adding reviewers or mandating interface actions is insufficient.
Ultimately, effective oversight depends on how interfaces structure individual assessment, whether reviewers receive sufficiently independent evidence, and how procedures resolve disagreement.
\end{abstract}



\begin{teaserfigure}
    \includegraphics[width=\textwidth]{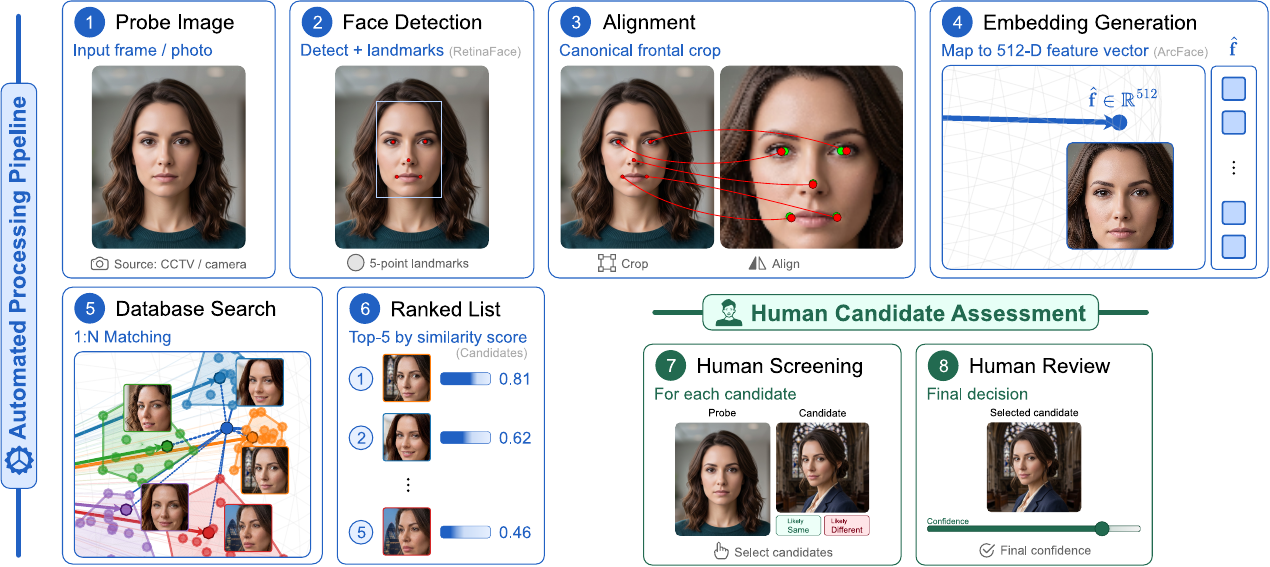}
    \centering
    \caption{Retrospective facial-recognition workflow reconstructed in this study. The Automated Processing Pipeline (blue) returns a ranked candidate list with similarity scores. \HumanCandidateAssessmentTitle{} (green) separates candidate-level \ScreeningStage{} from \ReviewStage{}, where a reviewer produces a \ReviewOutcome{} by selecting a candidate or rejecting the list and then reports confidence. (No real people are shown. All depicted faces are AI-generated illustrations.)}
    \Description{A wide diagram separates a blue automated processing pipeline from a green human candidate-assessment stage. The automated section contains six numbered steps. Step 1 shows an AI-generated probe face labeled as an input frame or photo. Step 2 places a rectangular face box and five red landmarks over the probe. Step 3 connects those landmarks to an enlarged, aligned frontal crop. Step 4 maps the aligned face to a point in a 512-dimensional feature space. Step 5 depicts a one-to-many database search across colored clusters of face embeddings. Step 6 presents a ranked top-five list, with ranks 1, 2, and 5 shown at example scores of 0.81, 0.62, and 0.46. The green section contains Step 7, Human Screening, where the probe and one candidate appear beside likely-same and likely-different controls, and Step 8, Human Review, where one candidate is selected and confidence is set on a slider. The arrangement shows that the automated pipeline determines the candidates, order, and scores before human screening and review. No real people are shown. All depicted faces are AI-generated illustrations.}
    \label{fig:teaser}
\end{teaserfigure}

\maketitle

\section{Introduction}
\label{sec:introduction}

Consider a serious incident at a transit station. Investigators recover a low-quality CCTV image (the \emph{probe}) of a person they seek to identify.
A legally authorized retrospective facial-recognition search compares it against a reference database and returns five candidates ranked by algorithmic similarity.
Yet neither rank nor score guarantees identity, and the sought person may be absent.
Thus, a human-in-the-loop must decide what follows from this list during human \emph{\CandidateAssessment{}}. This involves two stages: During human \emph{\ScreeningStage{}}, the reviewer classifies each candidate as plausible or implausible (\emph{\ScreeningJudgment{}}). During human \emph{\ReviewStage{}}, they select one candidate or reject the complete list, producing a case-level \emph{\ReviewOutcome{}}.
Both stages operate within a search space already constrained and scored by the system. An early error can remove a true candidate, while a plausible distractor (a non-matching candidate) may become an investigative lead.
Now consider an independent second reviewer who receives the same probe and candidate list without seeing the first reviewer's decisions.
This separation prevents direct influence but not shared errors: Both reviewers see the same ranks, scores, and visual alternatives. They may disagree or select the same wrong candidate.
Thus, a second reviewer's value heavily depends on the shared~interface.

This scenario, grounded in current operational and forensic practice, European legal requirements, and practitioner validation, exposes two connected HCI design problems:
\textbf{(1)~Interaction design:} Forensic guidance describes assessment as moving from an initial overview to detailed comparison of visible facial regions while retaining the complete face as context~\citep{FISWG_Methodology_2019,ENFSI_BPM_Facial_Image_Comparison_2018}. It remains unclear whether an \emph{\OverviewOnly{}} design (i.e.,\ presenting the probe with the ranked list) sufficiently supports this comparison or whether \FocusedInspection{} (an optional or mandatory pairwise \DetailView{} of enlarged facial regions) can improve it.
\textbf{(2)~Procedural design:} The process dictates which combinations of separate \ReviewOutcomes{} allow progression and how disagreements are handled.
Effective human oversight requires solving both~\citep{sterzQuestEffectivenessHuman2024}.

Existing work documents errors in unfamiliar-face matching and candidate lists~\citep{phillips_2018_face_recognition_accuracy,white_2015_candidate_lists,heyer_2018_candidate_lists}, examines human--AI reliance~\citep{schemmer_2023_appropriate_reliance,schoeffer_2025_ai_reliance_decision_quality}, and shows that aggregating judgments can improve performance~\citep{phillips_2018_face_recognition_accuracy,phillips_2025_partnership}.
Yet three connected gaps remain:
\textbf{(1)~Legal:} For covered high-risk biometric-identification systems, the \EUAIAct{} requires an identification to be separately verified and confirmed by at least two natural persons with the necessary competence, training, and authority, but does not specify how separate assessments should constrain progression or how disagreement should be resolved~\citep[Art.~14(4)--(5)]{EU_AI_Act_2024}.
\textbf{(2)~Practical:} Operational guidance treats automated retrieval as producing a ranked candidate list for human assessment rather than an identification~\citep{ENFSI_Guideline_FRT_2022,FISWG_Testing_2020}. It does not establish how an interface should enable reviewers to contest that list and reject it when the sought person is absent.
\textbf{(3)~Empirical:} Prior studies separately examine candidate selection \citep{white_2015_candidate_lists,heyer_2018_candidate_lists}, comparison support \citep{estevez_2025_decision_support,howard_2020_human_algorithm_teaming}, and judgment aggregation \citep{phillips_2018_face_recognition_accuracy,phillips_2025_partnership}. They do not trace how \ScreeningStage{}, \ReviewStage{}, and a two-person outcome interact within one workflow. As a result, studying components individually cannot reveal whether a safeguard prevents errors from progressing or simply shifts them elsewhere in the workflow.

To address these connected gaps and inform how formal oversight requirements can be implemented in practice, we raise three research questions (RQs) about \HumanCandidateAssessment{}:

\begingroup
\renewcommand{\labelenumi}{(RQ\arabic{enumi})}
\begin{enumerate}
    \item \textbf{\ScreeningStage{}.} How accurately do people classify candidates as plausible or implausible during \ScreeningStage{} when the sought person is clearly present, difficult to distinguish, or absent from the displayed candidate list?
    \item \textbf{\FocusedInspectionTitle{}.} How does providing \FocusedInspection{} as an optional or mandatory interface feature affect decisions during \ScreeningStage{} and \ReviewStage{}?
    \item \textbf{Two-Person Confirmation.} Which correct, incorrect, and unresolved outcomes result when a candidate is confirmed only if two independent reviewers select the same candidate?
\end{enumerate}
\endgroup

To answer these questions, we first derived \DesignRequirements{} for \HumanCandidateAssessment{} from a reconstructed law-enforce\-ment workflow informed by public operational and forensic guidance, European legal requirements, and practitioner validation. We operationalized them through \DesignPrinciples{} into a prototype and study workflow spanning candidate generation, \ScreeningStage{}, and \ReviewStage{} (Figure~\ref{fig:teaser}). We evaluated the resulting prototype with $150$ non-communicating pairs of predominantly non-specialist participants ($N=300$).
Using the collected data, we compare \emph{\OverviewOnly{}}, \emph{\OptionalFocusedInspection{}}, and \emph{\RequiredFocusedInspection{}} across $2{,}700$ participant--case assessments, $13{,}500$ candidate-level \ScreeningJudgments{}, and $1{,}350$ pair--cases.

Under \OverviewOnly{}, \ReviewOutcomes{} were mostly correct for clear matches, but performance dropped when the candidate list was ambiguous or omitted the sought person.
\FocusedInspectionCap{} shifted decisions toward rejection, improving accuracy when rejection was correct but reducing it when a correct candidate was present and inspection was mandatory.
Requiring agreement between two reviewers blocked many divergent errors from progressing, yet difficult cases often remained unresolved and some pairs still confirmed a wrong candidate.

We make three contributions:
\textbf{(1)}~a law-grounded, practitioner-validated reconstruction of a retrospective facial-recognition candi\-date-assessment workflow and corresponding design requirements for \ScreeningStage{}, \ReviewStage{}, and an independent second assessment;
\textbf{(2)}~a configurable study interface for two-stage candidate assessment and a controlled pairing procedure that applies \ExactTwoPersonConfirmation{} to independently completed reviews;
\textbf{(3)}~an empirical evaluation showing how case structure and \OptionalFocusedInspectionShort{} versus \RequiredFocusedInspection{} shape individual and paired decisions.

Additional reviewers and mandatory interface actions are not by themselves sufficient for effective oversight.
This has direct consequences for translating oversight requirements in legal frameworks such as the \EUAIAct{} into practice: Safeguards meant to protect fundamental rights become operational through concrete interfaces and procedures, where design choices can shift judgment, preserve shared errors, or leave disagreement unresolved.
As our investigation shows, these interfaces must therefore be evaluated with three objectives: Improving individual judgment, preventing erroneous selections from becoming confirmed outcomes, and identifying unresolved disagreement requiring a subsequent procedure.

\section{Related Work}
\label{sec:related-work}

\subsection{Ranked Candidate Lists as Algorithmically Structured Decision Spaces}

Facial-recognition evaluations distinguish \emph{verification}, which compares two images, from \emph{identification}, which searches a probe against a reference database \citep{nist_frte11_2026,nist_frte1n_2026}. Identification produces a ranked candidate list rather than an established identity. Its composition depends on the model, database, thresholds, and configured length. Similarity scores order this system-specific search space but are not match probabilities. In open-set search, the sought identity may be absent from the database or displayed results.

Evaluations such as NIST's FRTE primarily characterize automated retrieval, even where the benchmark assumes subsequent human review \citep{nist_frte1n_2026}. Its 1:N investigation benchmark defines performance by whether the algorithm places a match at rank~1. For non-matching searches, reviewers are expected to reject all candidates, but the benchmark does not measure whether they can do so, leaving human oversight outside the measured system boundary.

We examine this part of human oversight by including lists that omit the sought person. In these cases, the correct decision is to reject the entire list.

\subsection{Human Performance in Assessing Candidate Lists}

Candidate-list studies show why this boundary matters. Human assessment introduces substantial error even among trained passport officers, and list length and reviewer experience influence how search results are used \citep{white_2015_candidate_lists,heyer_2018_candidate_lists}. Ignoring these decisions can therefore create a mismatch between benchmarked and operational accuracy. Operational guidance likewise treats ranked outputs as candidates for examination rather than self-executing identifications \citep{ENFSI_Guideline_FRT_2022,FISWG_Testing_2020}. Automated retrieval and \HumanCandidateAssessment{} therefore form a coupled decision system.

This coupling starts before \ReviewStage{}:
The system determines which candidates reviewers see and in what order, while \ScreeningStage{} influences which candidates are considered in the \ReviewOutcome{}.
Lists that omit the sought identity are particularly diagnostic because choosing the ``best available'' face accepts the premise of the list, whereas rejecting all candidates treats it as contestable.
Existing studies emphasize final judgments about whether the list contains the sought identity or which candidate matches it under a fixed presentation \citep{white_2015_candidate_lists,heyer_2018_candidate_lists}.
We record candidate-level plausibility judgments separately from the \ReviewOutcome{}. This lets us trace whether reviewers retain the correct candidate during \ScreeningStage{} or recover it during \ReviewStage{} after judging it implausible.

\subsection{Human Performance and Limitations in Unfamiliar-Face Matching}

Unfamiliar-face matching varies substantially across reviewers and image conditions. Forensic expertise and exceptional face-recognition ability (``super-recognizers'') can improve performance but do not eliminate error \citep{phillips_2018_face_recognition_accuracy}. Image quality, pose, illumination, expression, age differences, and occlusion change which evidence can be compared \citep{zeng_2020_occlusion,ENFSI_BPM_Facial_Image_Comparison_2018}. Candidate lists compound these challenges through multiple ordered alternatives, creating opportunities to select plausible distractors or discard true matches. To examine how assessment varies with the plausibility of alternatives, we compare lists where the sought person is readily distinguishable with those where visually similar candidates make the match harder to discern.

\subsection{Appropriate Reliance and Its Limits for Candidate Lists}

Human--AI research commonly describes \emph{appropriate reliance} as accepting correct AI advice while rejecting incorrect advice~\citep{schemmer_2023_appropriate_reliance,schoeffer_2025_ai_reliance_decision_quality}. This is often measured through sequential tasks in which participants make an initial unaided judgment and may revise it after receiving a categorical AI recommendation~\citep{schemmer_2023_appropriate_reliance,eckhardt_AoR}.

In one-to-one face matching, participants tended to follow AI advice less often when it was presented after an initial judgment~\citep{Kokje2026}. Adding similarity scores to binary AI advice increased overall reliance and response certainty and slightly improved overall accuracy, but did not significantly improve accuracy on trials with incorrect advice \citep{Kokje_Human_Teaming}.

Candidate-list assessment differs because the AI provides ranked alternatives rather than a single match/mismatch recommendation. In this setting, automation bias could arise if reviewers give rank or score undue weight relative to facial evidence. Selecting highly ranked candidates alone does not establish such bias, since these candidates may also be more visually similar to the probe.

We therefore examine \emph{reliance-related behavior in an AI-structured candidate list}: lead preservation and distractor retention, \ListRejection{}, associations with rank and score, and the \ScreeningStage{}-to-\ReviewStage{}~pathway.

\begin{figure*}[!t]
  \centering
  \includegraphics[width=\linewidth]{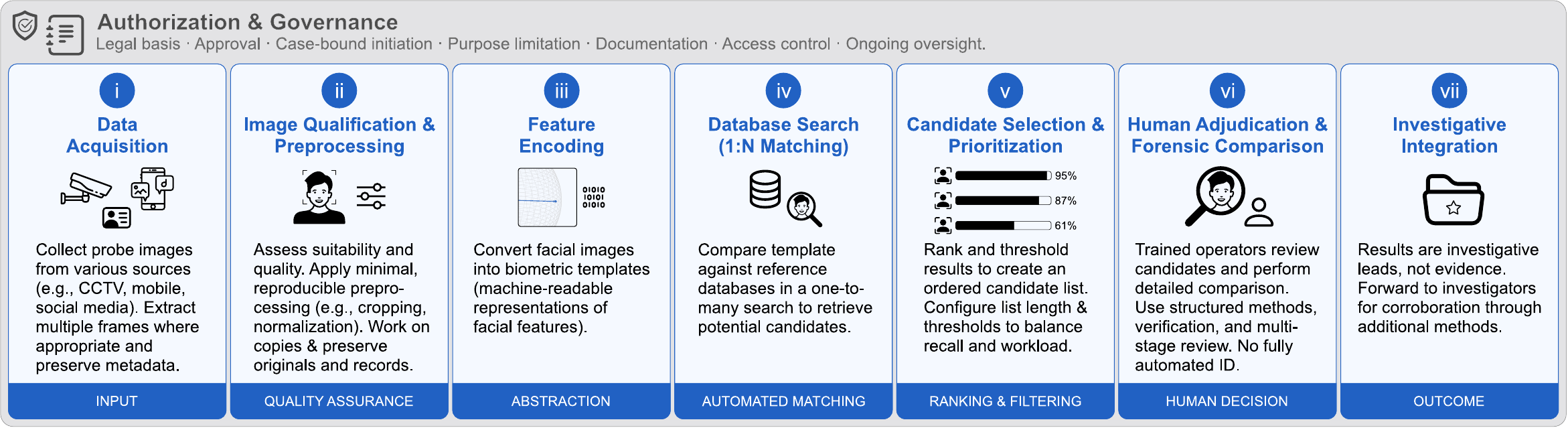}
  \caption{Reconstructed retrospective facial-recognition workflow and its decision boundaries. Authorization and governance provide the legal and procedural foundation for stages~(i)--(vii). Stages~(i)--(v) acquire and transform a probe into a ranked candidate list. Stage~(vi) marks the transition to human adjudication and forensic comparison. Stage~(vii) integrates a reviewed result into the wider investigation.}
  \Description{Seven numbered cards form a horizontal workflow from stage (i) through stage (vii), enclosed by a gray frame labeled Authorization \& Governance. The frame lists legal basis, approval, case-bound initiation, purpose limitation, documentation, access control, and ongoing oversight. Each card contains a title, an icon, a short explanation, and a blue footer naming its functional category. Stage (i), data acquisition, shows camera, mobile-device, social-media, and identity-document sources and describes preserving metadata. Stage (ii), image qualification and preprocessing, covers suitability, quality, minimal reproducible preprocessing, and preservation of originals. Stage (iii), feature encoding, converts a facial image into a machine-readable biometric template. Stage (iv), Database Search, depicts one-to-many comparison against reference databases. Stage (v), candidate selection and prioritization, shows three scored results and describes ranking, thresholds, and configured list length. Stage (vi), human adjudication and forensic comparison, shows a trained operator examining a face and states that structured comparison, verification, and multi-stage review do not constitute fully automated identification. Stage (vii), investigative integration, shows a case folder and states that results are investigative leads requiring corroboration, not evidence. The footer categories progress from input through quality assurance, abstraction, automated matching, ranking and filtering, human decision, and outcome.}
  \label{fig:legal-workflow}
\end{figure*}

\subsection{Supporting Focused Face Comparison Through Focused Inspection}

Face perception combines holistic configuration with individual features \citep{piepers_2012_holistic}. Feature utility is comparison-specific: External regions can matter, no fixed internal region is always diagnostic, and inspecting internal regions can support face learning and comparison~\citep{Henderson_2005}. Forensic guidance similarly recommends examining visible components while retaining holistic context and accounting for image-specific quality \citep{FISWG_Methodology_2019,FISWG_Feature_List_2018,ENFSI_BPM_Facial_Image_Comparison_2018}.

Our \FocusedInspection{} accordingly enlarges corresponding eyes, nose, and mouth regions while retaining both complete faces, providing a bounded and standardized comparison opportunity. Availability and mandatory use must nevertheless be distinguished: Additional information can increase cognitive load, and mandatory interaction establishes exposure rather than engagement. Face-matching aids can also alter criteria and confidence depending on task difficulty and machine accuracy \citep{estevez_2025_decision_support,howard_2020_human_algorithm_teaming}.

Cognitive forcing introduces constraints intended to interrupt heuristic acceptance of AI output. Such interventions can reduce overreliance, but their effects depend on motivation and task difficulty and may reduce acceptability or reliance on correct advice~\citep{bucincaTrustThinkCognitive2021,dejongCognitiveForcingBetter2025}. In one-to-one face matching, controlling when AI advice appeared similarly changed reliance without improving overall performance \citep{Kokje2026}. We therefore treat \RequiredFocusedInspection{} as a bounded cognitive-forcing intervention and distinguish it from voluntary access to the same support (\OptionalFocusedInspection{}).

\subsection{From Individual Assessment to an Independent Second Reviewer}

Aggregates of examiners, super-recognizers, or human and algorithmic decisions can outperform individual judgments under suitable fusion rules \citep{phillips_2018_face_recognition_accuracy,phillips_2025_partnership}. Such retrospective aggregation differs from an operational gate in which a candidate progresses only when an independent second reviewer selects the same candidate. Persistent second opinions can reduce acceptance of incorrect AI advice but also increase rejection of correct advice, whereas user-requested opinions produce different patterns \citep{DoesMoreAdviceHelp_2024}. Redundant monitoring can likewise lose its team advantage when shared responsibility reduces individual cross-checking \citep{redundantAutomation_2018}. Although these paradigms differ from two complete, blind assessments, they show that the value of additional human input depends on information, responsibility, and decision order.

Separation prevents direct interpersonal anchoring but does not make the evidence independent: Both reviewers receive the same probe, top-\(k\) cutoff, ranks, scores, and distractors. Agreement within this shared AI-structured space is therefore not uniformly desirable. We distinguish \ExactTwoPersonConfirmation{} of the true candidate, \FalseConfirmation{} of the same wrong candidate, correct \JointListRejection{} when the list omits the sought identity, and \NoConsensus{}. Our study connects these pair outcomes to the preceding individual interactions across evidential situations and interface conditions.

\section{From Operational Requirements to Design}
\label{sec:practice-to-design}

\subsection{Reconstructing the Workflow}

Retrospective facial recognition combines legal authorization, image preparation, automated database search, human assessment, and follow-up investigations.
Public sources provide only a partial view of how agencies carry out this process. Available documents may be redacted, and important procedural details remain internal to agencies.
We compared the sequence of steps across public operating procedures and used recurring steps to define the workflow stages. We then consulted forensic guidance to clarify the tasks within those stages and identify where decisions are made.

Figure~\ref{fig:legal-workflow} summarizes the reconstructed workflow. It groups the stages into automated candidate generation (stages~i--v), human adjudication and forensic comparison (stage~vi), and investigative follow-up (stage~vii).
The workflow assumes lawful, case-bound authorization, with governance requirements applying throughout.
Candidates carried forward into stage~(vii) remain investigative leads that require corroboration \citep{Cheshire_RFR_DPIA_2026,Merseyside_RFR_2025,FBI_PIA_NGI_IPS_2024,HomeAffairs_FIS_2018}.

During candidate generation, image preparation and search settings shape which candidates appear on the ranked list. Forensic guidance calls for minimal, reproducible preprocessing to preserve the source material \citep{ENFSI_Guideline_FRT_2022,FISWG_ImageProcessing_2022}. The operating procedures describe how the ranked list is passed to reviewers \citep{Cheshire_RFR_SOP_2026,Merseyside_RFR_2025}, and forensic guidance describes how reviewers assess and compare candidates \citep{ENFSI_Guideline_FRT_2022,FISWG_Methodology_2019}. Identity judgments are made during human review \citep{ENFSI_Guideline_FRT_2022,FBI_PIA_NGI_IPS_2024,FISWG_Testing_2020}. We set the boundary between stages~(v) and~(vi) at this handoff.

Within stage~(vi), we use \HumanCandidateAssessment{} as an umbrella term for the judgments involved in assessing an already generated candidate list. In our study, this assessment comprised two linked decisions. During \ScreeningStage{}, participants judged each candidate's plausibility. During \ReviewStage{}, they selected one candidate or rejected the list. Recording both decisions let us trace whether candidates dismissed during \ScreeningStage{} were later selected.

\begin{table*}[t]
\centering
\small
\caption{Design requirements (DRs) derived from the reconstructed
\HumanCandidateAssessment{} and the corresponding design principles (DPs) used
to operationalize them in the study.}
\Description{A three-column table pairs seven design requirements with their corresponding design principles. The first column identifies each DR and DP pair. The second states what the design must achieve, and the third states how the study operationalizes it. Two rows under Workflow Boundary cover a scoped candidate-assessment context and contestable, non-determinative output. Three rows under human interaction cover assessable facial evidence, separate Screening judgments and Review outcomes, and observable behavior across Clear, Ambiguous, and Absent@5 cases. Two rows under procedural oversight cover an independent second assessment and logging sufficient to reconstruct individual interactions and pair outcomes.}
\label{tab:design-requirements}
\begin{tabular}{p{0.075\textwidth}p{0.39\textwidth}p{0.45\textwidth}}
\toprule
\textbf{ID} & \textbf{Design Requirement---What?} & \textbf{Design Principle---How?} \\
\midrule
\multicolumn{3}{l}{\textbf{Workflow Boundary}} \\
\addlinespace[2pt]
DR1/DP1 & \textbf{Scoped \HumanCandidateAssessment{}.} Preserve a case-bound, non-deployment research context. & Fix authorization, probe acquisition, reference-database choice, and downstream action outside the experimental task. \\
\addlinespace
DR2/DP2 & \textbf{Non-determinative output.} A ranked result must remain contestable. & Present a ranked top-5 candidate list with system-specific scores and an explicit option to reject the complete list. \\
\midrule
\multicolumn{3}{l}{\textbf{Human Interaction}} \\
\addlinespace[2pt]
DR3/DP3 & \textbf{Human-assessable evidence.} Support comparison without declaring any feature decisive. & Preserve full-face context and provide corresponding eyes, nose, and mouth regions for \FocusedInspection. \\
\addlinespace
DR4/DP4 & \textbf{Structured \HumanCandidateAssessment{}.} Make intermediate and case-level decisions distinct. & Separate candidate-level \ScreeningJudgments{} from the candidate-or-none \ReviewOutcome{}. \\
\addlinespace
DR5/DP5 & \textbf{Observable behavior across evidential situations.} Expose different ways in which a ranked list can support or mislead. & Hold the task constant across \ClearCase{}, \AmbiguousCase{}, and \AbsentFiveCase{} cases while recording decisions, confidence, and interactions. \\
\midrule
\multicolumn{3}{l}{\textbf{Procedural Oversight}} \\
\addlinespace[2pt]
DR6/DP6 & \textbf{Independent second \HumanCandidateAssessment{}.} Prevent direct influence between reviewers. & Assign the same probe and candidate list to separate participants while withholding the other person's decisions. \\
\addlinespace
DR7/DP7 & \textbf{Reconstructable process.} Preserve the evidence needed to distinguish voluntary use, enforced use, and pair outcomes. & Log state transitions and relevant interactions, retain individual records, and derive pair-level outcomes without rewriting them. \\
\bottomrule
\end{tabular}
\end{table*}

\subsection{Human Oversight Across German and European Legal Frameworks}

Germany provides the reference jurisdiction for the following legal positioning. The automated processing of facial images for law enforcement interferes with protected informational and data-protection interests and requires a sufficiently specific legal basis. We first discussed the workflow's legal basis with researchers in criminal law and a criminal-justice practitioner. We then examined the individual workflow stages with \CriminalLawScholar{} in relation to German criminal procedure and data-protection law. This analysis clarified an overarching authorization requirement. Technical and operational plausibility does not make the complete workflow legally available under a general authorization. Our paper therefore assumes a case-bound lawful search rather than claiming our research system is deployable in Germany~\citep{Gesicht_Gericht,BDSG_2018}.

The same distinction limits what may happen after automated matching. Under Section~54(1) of the German Federal Data Protection Act, a decision based solely on automated processing that produces an adverse legal effect or similarly significant impact requires authorization by law \citep[\S~54]{BDSG_2018}. A candidate list must therefore remain non-determinative within the reconstructed workflow. Stage~(vi) supplies a human decision point, and stage~(vii) preserves the result as an investigative lead requiring contextual evaluation and corroboration. Merely including an oversight person, however, does not establish effective oversight if the person cannot understand, contest, or reject the ranked output~\citep{sterzQuestEffectivenessHuman2024}.

The European framework specifies these interaction requirements. For high-risk AI systems, Article~14(4) of the \EUAIAct{} requires oversight measures that enable people to understand relevant capabilities and limitations, remain aware of possible automation bias, correctly interpret outputs, and disregard, override, or reverse them.
For high-risk remote biometric-identification systems under Annex~III, Article~14(5) additionally requires separate verification and confirmation by at least two natural persons with the necessary competence, training, and authority before any action or decision can be taken on the basis of an identification.
The regulation qualifies this two-person requirement where applicable Union or national law considers it disproportionate for law enforcement or the other listed public contexts \citep[Art.~14(4)--(5)]{EU_AI_Act_2024}.

For the interface, these provisions require that reviewers can interpret and contest ranked outputs.
For the review procedure, our legal consultation supported interpreting separate verification and confirmation as requiring each reviewer to form an independent judgment. These judgments must meaningfully constrain subsequent action.
The provisions leave the design of specific interfaces and review procedures open, making their effectiveness a question for HCI design and evaluation.
We use effective oversight to refer to the combined operation of the safeguards built into the interface and the review procedure.
These requirements motivate our controlled study of oversight. Certification of \EUAIAct{} compliance lies outside the study's scope.

\subsection{Artifact-Level Practitioner Validation}

To assess the practical plausibility of the resulting reconstructed workflow and study setup, we conducted a five-hour focus group with five \PractitionerAgency{}.
The agency's central role in providing facial-recognition capabilities to German police authorities motivated its selection \citep{BKA_GES}.
Participants belonged to its facial-recognition unit and included technical staff involved in system development and police officers using the system.
We first presented the candidate-generation pipeline described in Section~\ref{sec:testbed} and discussed its implementation with the technical participants.
We then walked through a concrete case in the study interface, demonstrating the process sequence, ranked candidate list, and participant tasks.
Participants considered the technical pipeline and the experimental operationalization sufficiently plausible for controlled empirical research.
A demonstration of the operational facial-recognition system further informed our interface design.
The consultation provided an artifact-level plausibility assessment within one institutional~setting.

\subsection{Design Requirements and Principles}

We translate our workflow reconstruction, legal analysis, and practitioner validation into seven paired \DesignRequirements{} (DRs) and \DesignPrinciples{} (DPs) in Table~\ref{tab:design-requirements}. In line with requirements-oriented design research, a requirement specifies what an artifact must enable or constrain, whereas a principle defines how the study operationalizes it \citep{Design_Reqs}.

A central requirement is to observe how reviewers respond as the evidence in the ranked list varies.
Clear matches alone tell us little about whether reviewers retain difficult leads or reject lists that omit the sought person. We therefore kept the assessment task constant across three case types. In \emph{\ClearCase{}} cases, the true match is readily distinguishable. In \emph{\AmbiguousCase{}} cases, it competes with plausible alternatives. In \emph{\AbsentFiveCase{}} cases, none of the five displayed candidates matches the probe.

\section{Technical Foundation for Controlled Candidate Lists}
\label{sec:testbed}

Constructing the three case types required control over which lists participants see while preserving the relationships produced by a face search. Mocking candidate images, ranks, and scores independently would sever their connection to the same search. An opaque hosted service would limit our ability to inspect how those outputs were generated. We therefore implemented our own end-to-end face-retrieval pipeline using established detection and embedding methods, then froze its configuration before case construction.

\subsection{Controlled Candidate Retrieval}

\RetinaFace{} detected faces and the landmarks used to align them, and \ArcFace{} encoded the aligned faces as normalized embeddings~\citep{RetinaFace,ArcFace}.\footnote{Our re-implementation was informed by the InsightFace implementations of RetinaFace and ArcFace (\url{https://www.insightface.ai/}).} We applied the same preprocessing to training, reference-database, and probe images. Appendix~\ref{app:technical-details} reports the architectures, training data, and retained artifacts.

\begin{figure}[t]
    \centering
    \includegraphics[width=\linewidth]{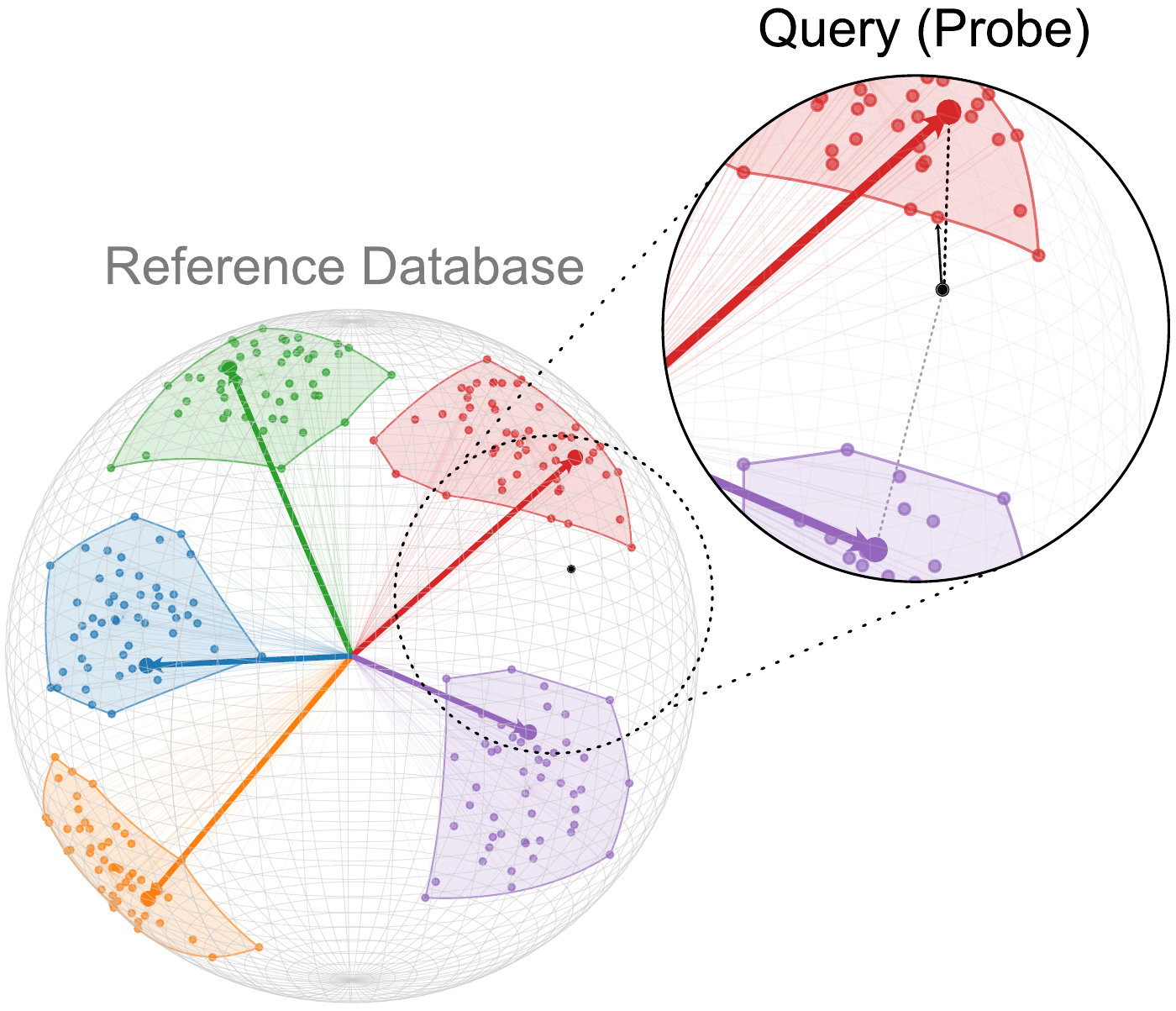}
    \caption{Reference database construction and two-stage query in the normalized \ArcFace{} embedding space. Left: Selected enrollment images form clusters around quality-weighted identity templates. Right: A probe is first compared with all identity templates to retrieve the five highest-ranked candidate identities, then with the selected image embeddings of those identities to choose one concrete candidate image and score per identity. The sphere is a schematic projection. The implemented embeddings have 512 dimensions.}
    \Description{A schematic projection shows a large sphere labeled Reference Database and a circular magnified inset labeled Query (Probe). The reference sphere contains blue, orange, green, red, and purple identity clusters. Each cluster consists of many small image-embedding points inside a translucent polygonal boundary. A thick colored vector extends from the common center to a larger point representing that identity's aggregated template. A dotted circle encloses the red and purple area of the reference sphere and connects it to the query inset. The inset contains portions of the red and purple clusters, a black probe point and vector, dotted comparisons to identity templates, and a solid comparison within the retrieved red cluster. These elements depict template-level candidate retrieval followed by image-level refinement. The spherical geometry is illustrative rather than a literal representation of the 512-dimensional embedding space.}
    \label{fig:gallery-query}
\end{figure}

We built the reference database from a subset of \VGGFaceTwo{} with disjoint enrollment and probe images \citep{VGGFace2}.
As Figure~\ref{fig:gallery-query} shows, enrollment images were selected for quality and embedding diversity, then combined into identity templates using weights based on detection confidence and a Laplacian-variance sharpness proxy \citep{sharpness_proxy,face-template,corseset}.
Each probe was first compared with all templates to retrieve the five highest-ranked identities. It was then compared with the retained image embeddings of those identities to select the most similar image and corresponding score for each identity \citep{DeepFace-EMD,Re-Ranking}. These scores were system-specific similarities, not match probabilities.

\subsection{Constructing and Validating Controlled Candidate Lists}

We selected cases from the top-five outputs using the true identity's presence and rank as well as score separation. \ClearCase{} probes placed the true identity at rank~1 and had a high leading score and top-two margin. \AmbiguousCase{} probes retained the true identity among the displayed five and prioritized small score gaps. For \AbsentFiveCase{} probes, the true identity was enrolled in the reference database but did not occur in the returned top five.

\begin{figure*}[t!]
  \centering
  \includegraphics[width=\linewidth]{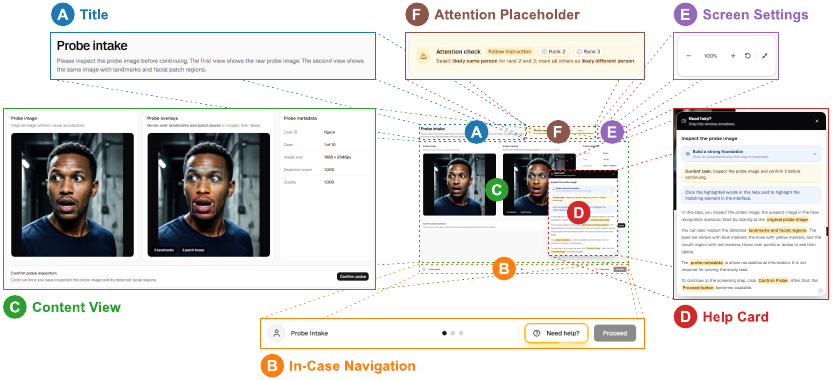}
  \caption{Persistent interface frame for the three-step case workflow, shown during \ProbeIntake{}. The fullscreen-oriented layout retains the same six regions throughout a case: (A) the current step and task description; (B) in-case navigation, progress, help access, and the gated proceed action; (C) the state-specific content view, here showing the raw probe, annotated probe, and metadata; (D) contextual task guidance; (E) screen-scaling and fullscreen controls; and (F) a reserved area for task-specific notices. (No real people are shown. All depicted faces are AI-generated illustrations.)}
  \Description{An annotated composite places a reduced screenshot of the full probe-intake interface in the center and connects it with colored dotted lines to six enlarged regions. Blue region A at upper left is titled Probe intake and instructs the participant to inspect the probe before continuing. Orange region B at the bottom shows the Probe Intake step, a three-dot progress indicator, a Need help button, and a disabled Proceed button. Green region C at lower left contains the original probe image, a second copy with eye, nose, and mouth boxes plus five landmarks, a metadata card, and a Confirm probe button. Red region D at right is an open draggable help card with an audio option, a current-task notice, highlighted instructions, and guidance about the original image, landmarks, facial regions, and confirmation. Purple region E at upper right shows the 100-percent zoom display, decrease and increase controls, reset, and fullscreen. Brown region F at upper center shows a yellow attention-check notice instructing the participant to follow a specified rank-based response pattern. No real people are shown. All depicted faces are AI-generated illustrations.}
  \label{fig:study-interface-overview}
\end{figure*}

We selected probes to instantiate the three evidential situations.
To reduce the influence of alignment errors on the controlled comparisons, we manually corrected landmarks where necessary and recomputed similarity scores (Appendix~\ref{app:technical-details}). Validation confirmed that the exported lists, ground-truth relations, scores, and facial regions matched the participant-facing stimuli.

As a result, \ClearCase{} lists have a mean leading score of $0.900$, a mean top-two margin of $0.438$, and the true identity at rank~1 in every case. \AmbiguousCase{} lists have a mean leading score of $0.558$, a mean margin of $0.038$, and contain the true identity at a mean displayed rank of $2.67$ (range $1$--$5$). \AbsentFiveCase{} lists have a mean leading score of $0.569$ and a mean margin of $0.056$. Their leading scores are therefore similar to those of the \AmbiguousCase{} lists, preventing absence from being inferred merely from uniformly low system scores.

\section{Interface for Human Candidate Assessment}
\label{sec:interface}

The interface operationalizes the design principles derived for \HumanCandidateAssessment{} in stage~(vi) of the reconstructed workflow (Table~\ref{tab:design-requirements}).
It supports candidate-level \ScreeningStage{} and case-level \ReviewStage{} while keeping probe acquisition, retrieval configuration, and downstream action outside the task (DP1).

\subsection{A Persistent Frame for the Case Workflow}

Each case follows three sequential states: \ProbeIntakeCap{}, \ScreeningStage{}, and \ReviewStage{} within the persistent fullscreen frame shown in Figure~\ref{fig:study-interface-overview}.
Regions A, B, and D--F form a fixed frame providing state cues, gated navigation, guidance, display controls, and notices, while region~C serves as the state-specific workspace. Container-specific scrolling and full-screen scaling maintain a stable spatial arrangement across devices. Case type is hidden, keeping task wording, candidate count, and primary controls fixed across \ClearCase{}, \AmbiguousCase{}, and \AbsentFiveCase{} cases (DP5).

During \ProbeIntake{} (shown in region~C of Figure~\ref{fig:study-interface-overview}), participants inspect the original and annotated probe together with its metadata before candidates appear. \ScreeningStage{} then requires one plausibility judgment per candidate, and \ReviewStage{} requires one candidate selection or complete list rejection (DP4). In every state, the proceed action remains disabled until all required inputs are complete, with each transition automatically timestamped (DP7).

\subsection{\ScreeningStage{} as Candidate-Level Assessment}

\begin{figure*}[pt]
  \centering
  \includegraphics[width=\linewidth]{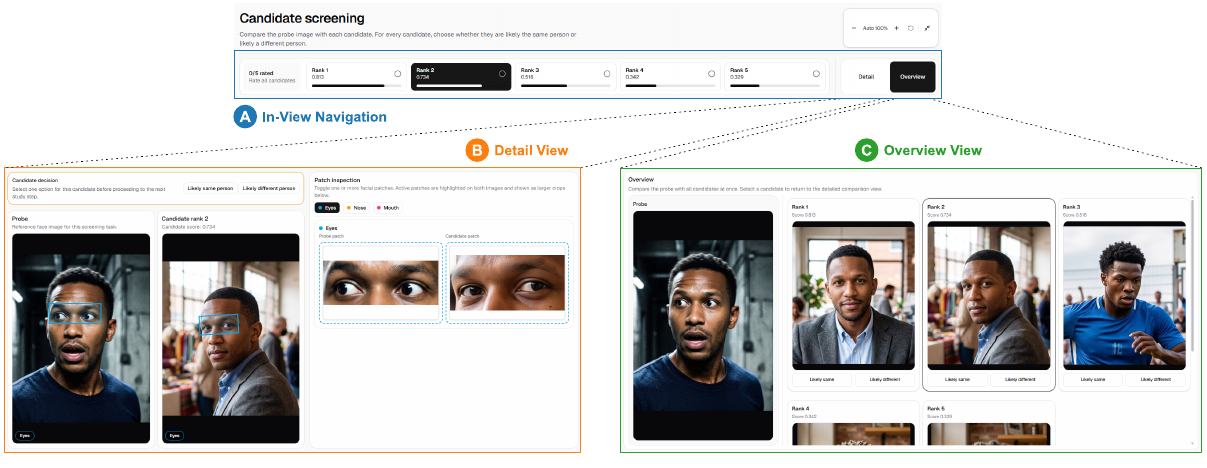}
  \caption{Content view for \ScreeningStage{}. (A) The \InViewNavigation{} exposes all five candidate ranks and system-specific scores, shows screening progress, selects the active candidate, and switches between the detail and overview representations. (B) The \DetailView{} supports a focused pairwise assessment of the probe and one candidate. (C) The \OverviewView{} preserves the probe alongside the complete ranked list. Every candidate must receive a binary \emph{likely same person} or \emph{likely different person} judgment before the case can proceed. (No real people are shown. All depicted faces are AI-generated illustrations.)}
  \Description{An annotated candidate-screening interface is divided into three regions connected by dotted guide lines. Blue region A across the top shows zero of five candidates rated, tabs for ranks 1 through 5 with scores and progress bars, and Detail and Overview controls. Rank 2 and Overview are shown as active. Orange region B below left expands the detail view. It contains likely same person and likely different person buttons, full probe and rank 2 candidate images with blue boxes over their eyes, toggles for eyes, nose, and mouth, and enlarged eye crops from both faces. Green region C below right expands the Overview View. A fixed probe card appears beside a scrollable ranked grid in which candidate cards show rank, score, face image, and the two binary screening controls. Ranks 1 through 3 are fully visible, while ranks 4 and 5 are partially visible below. No real people are shown. All depicted faces are AI-generated illustrations.}
  \label{fig:study-interface-screening}

  \vspace{2em}

  \includegraphics[width=\linewidth]{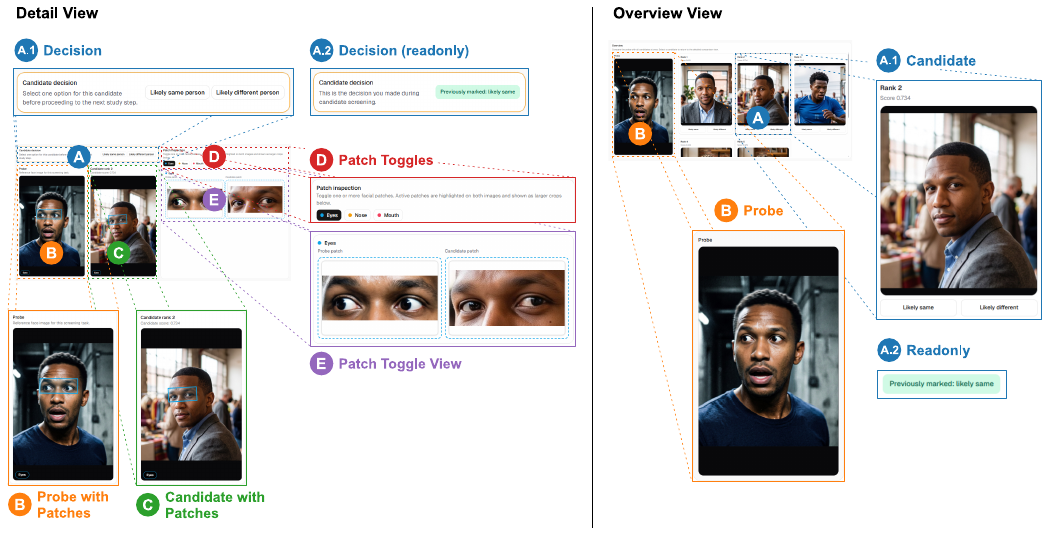}
  \caption{The two comparison representations reused across \ScreeningStage{} and \ReviewStage{}. Left, the \DetailView{} contains (A.1) the active \ScreeningStage{} controls or (A.2) their read-only \ReviewStage{} state, (B--C) the complete probe and candidate faces with corresponding region markers, (D) toggles for eyes, nose, and mouth, and (E) enlarged corresponding crops. Right, the \OverviewView{} keeps (B) the probe beside the ranked candidate container, whose cards contain (A.1) rank, score, face, and active controls or (A.2) the previous \ScreeningJudgment{} in read-only form. (No real people are shown. All depicted faces are AI-generated illustrations.)}
  \Description{A vertical divider separates annotated detail view and Overview View diagrams. In the detail view on the left, a small source screenshot is connected to five enlarged components. A.1 is an interactive candidate-decision box with likely same person and likely different person buttons. A.2 is its Review-stage read-only form, shown as a green Previously marked: Likely same label. B and C are full probe and rank~2 candidate images with corresponding blue eye-region boxes. D contains patch toggles for Eyes, Nose, and Mouth, with Eyes active. E shows the resulting probe and candidate eye crops side by side. In the Overview View on the right, a small ranked-list screenshot is decomposed into B, the fixed probe card, and A.1, a rank~2 candidate card with score 0.734 and two decision buttons. A.2 shows the candidate card's green read-only screening status. No real people are shown. All depicted faces are AI-generated illustrations.}
  \label{fig:study-interface-detail-overview}
\end{figure*}

\begin{figure*}[t]
  \centering
  \includegraphics[width=\linewidth]{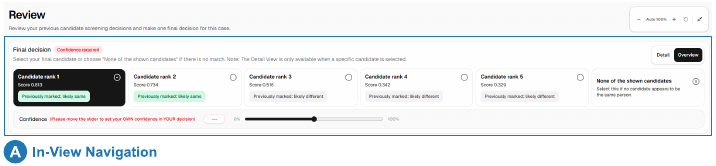}
  \caption{\ReviewStage{}-state \InViewNavigation{}. The five candidate options retain rank, system score, and the participant's read-only \ScreeningJudgment{}. A sixth option rejects all shown candidates. Selecting a candidate or rejecting the complete list establishes the \ReviewOutcome{}. The participant must then report confidence on a $0$--$100$ slider. The surrounding comparison views remain those in Figure~\ref{fig:study-interface-detail-overview}, but their \ScreeningStage{} controls are read-only.}
  \Description{A wide horizontal interface strip is titled Review. The upper row is labeled Final decision and contains six selectable outcome cards. Five cards represent Candidate ranks 1 through 5 and show scores of 0.813, 0.734, 0.516, 0.342, and 0.329 together with the participant's previous likely-same or likely-different screening status. Rank~1 is selected and has a dark background. The sixth card, None of the shown candidates, offers complete list rejection. Detail and Overview controls appear at the upper right, with Overview active. The lower row is labeled Confidence and contains a red instruction to move the slider, endpoints at zero and 100 percent, and a slider handle.}
  \label{fig:study-interface-review}
\end{figure*}

After probe confirmation, region~C becomes the \ScreeningStage{} work\-space (Figure~\ref{fig:study-interface-screening}). The \InViewNavigation{}~(A) retains the top-five structure, displaying candidate ranks and scores without framing them as probabilities or identity decisions. Participants can navigate among candidates and toggle between the \OverviewView{}~(C) for global context and the \DetailView{}~(B) for pairwise comparison.

For each candidate, participants must record a binary \ScreeningJudgment{} (\emph{likely same person} vs.\ \emph{likely different person}) before \ReviewStage{} becomes available.
This ensures that no candidate is skipped and that rank~1 is assessed like any other candidate, rather than treated as the system's recommendation.
The interface logs each judgment in real time to implement DP4 and capture process evidence for DP5 and DP7.

\subsection{Overview and Detail Views}

Figure~\ref{fig:study-interface-detail-overview} contrasts the \DetailView{} (left) and \OverviewView{} (right) used across \ScreeningStage{} and \ReviewStage{}. In the \OverviewView{}, the fixed probe~(B) sits beside a scrollable container of candidate cards, each standardizing context with rank, score, face image, and decision controls~(A.1). The \DetailView{} structures pairwise comparison by placing the probe~(B) and selected candidate~(C) side by side. Interactive toggles~(D) highlight corresponding regions (eyes, nose, mouth) on both faces while displaying enlarged, side-by-side crops~(E). Anchored in holistic facial context \citep{Henderson_2005,FISWG_Methodology_2019,ENFSI_BPM_Facial_Image_Comparison_2018}, this implements DP3 by standardizing feature-level comparison without declaring any region diagnostic.

Controls transition from interactive in \ScreeningStage{}~(A.1) to read-only in \ReviewStage{}~(A.2). This reuse holds visual evidence constant while preventing the \ReviewOutcome{} from rewriting prior candidate judgments (DP4, DP7). Access to the \DetailView{} and crops constitutes our primary manipulation: Unavailable in \OverviewOnly{}, and available under differing access rules in \OptionalFocusedInspection{} and \RequiredFocusedInspection{} (Section~\ref{sec:main-study}).

\subsection{\ReviewStage{} as a Case-Level Decision}

During \ReviewStage{}, the interface shifts the decision scope from individual candidates to a list-level \ReviewOutcome{} (Figure~\ref{fig:study-interface-review}). Candidates preserve their rank, score, and prior \ScreeningJudgment{} in a read-only state. An explicit \emph{None of the shown candidates} option operationalizes contestability (DP2), ensuring the list does not force a selection. Selecting a candidate opens its pairwise view, whereas rejecting the list resolves the case. Participants then rate their decision confidence ($0$--$100$) before proceeding. The web application manages session resumption and isolates independent reviewers without exposing prior choices (DP6). To support reproducibility, the codebase, container configuration, and data schemas are provided with the paper.\InterfaceRepositoryAccess{}
\section{Study Design}
\label{sec:main-study}

\begin{figure*}[t]
  \centering
  \includegraphics[width=\linewidth]{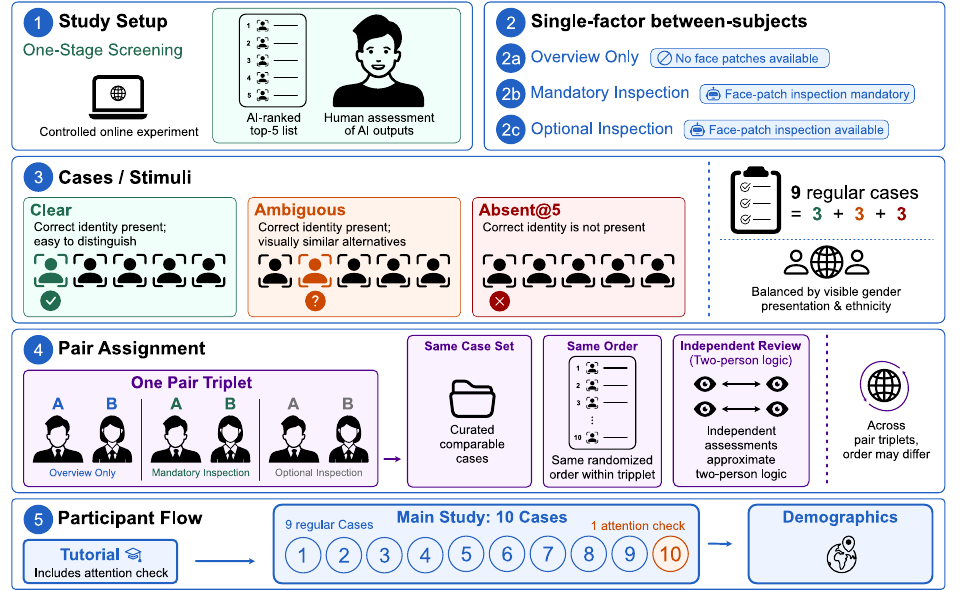}
  \caption{Overview of the controlled online study. (1) Participants perform a one-stage assessment of an AI-ranked top-five list. (2) A single between-subjects factor determines whether focused face-patch inspection is unavailable, mandatory before screening, or optionally available. (3) Each participant receives nine regular cases---three \ClearCase{}, three \AmbiguousCase{}, and three \AbsentFiveCase{}. (4) A matched pair triplet comprises one independent-review pair per condition. All three pairs receive the same case set and order. (5) After a tutorial with its onboarding check, participants complete the nine regular cases and one main-task attention-check case before the demographic questionnaire.}
  \Description{A five-part study-design diagram is arranged in horizontal bands. Part 1, Study Setup, combines a laptop labeled controlled online experiment with an AI-ranked top-five list and a person labeled human assessment of AI outputs. Part 2 lists the single between-subjects factor and its three levels: Overview Only with no face patches, Mandatory Inspection with required face-patch inspection, and Optional Inspection with face-patch inspection available. Part 3 shows green Clear, orange Ambiguous, and red Absent@5 case cards, each illustrated by a probe and five candidates. The Clear card marks an easily distinguishable correct identity, the Ambiguous card marks a correct identity among visually similar alternatives, and the Absent@5 card marks that no displayed candidate is correct. A side panel states that each set contains three cases of each type and is balanced by visible gender presentation and ethnicity. Part 4 shows one pair triplet with two independent reviewers per condition. Adjacent boxes state that the three pairs receive the same matched case set and randomized order, that reviews are independent, and that order may differ across pair triplets. Part 5 proceeds from a tutorial with an attention check to ten main-study cases, comprising nine regular cases and one further attention check, and then to demographics.}
  \label{fig:study-design}
\end{figure*}

We embedded the reconstructed \HumanCandidateAssessment{} in an unmoderated controlled online experiment with participants recruited through \Prolific{}.\footnote{\url{https://www.prolific.com/}} The study was exploratory: Rather than testing directional hypotheses, it compares how the same ranked-list task unfolds under three interface conditions, three evidential situations, and independent repetition by two participants. Figure~\ref{fig:study-design} summarizes the five elements that connect the preceding system and interface design to the empirical evaluation.
The study was approved by \EthicsReviewBody{} (application no.~\EthicsApplicationNumber{}), and all participants provided informed consent.

\subsection{One-Stage Candidate-List Assessment}

Each case began with a fixed probe and an already generated ranked top-five candidate list. Participants did not make a 1:N identity decision before seeing the facial-recognition output of the AI system, since this would be an inherently different task.
Accordingly, the study does not measure appropriate reliance through a conventional two-stage design~\citep{eckhardt_AoR}.

Within this single AI-supported stage, participants completed distinct \ScreeningJudgments{} and \ReviewOutcomes{} as defined in Section~\ref{sec:interface}. We observe reliance-related behavior inside an AI-structured decision space: Which candidates are retained during \ScreeningStage{}, which \CandidateSelection{} or \ListRejection{} becomes the \ReviewOutcome{}, and how these outcomes relate to the shared rank and~score.

\subsection{Single-Factor Between-Subjects Conditions}

The sole between-subjects factor was the interface condition. Every participant used exactly one of three variants. The probe, five candidates, rank, score, decision wording, \ProbeIntake{}, \ReviewStage{} and confidence scale remained unchanged.

\paragraph{\OverviewOnly{}.}
Participants used only the \OverviewView{} with the complete probe and candidate faces, ranks, scores, and \ScreeningStage{} controls. The \DetailView{} and facial-region crops were unavailable.
This condition provides the simplest version of the task and served as the baseline. It uses the ranked-list format examined in prior candidate-list research~\citep{white_2015_candidate_lists,heyer_2018_candidate_lists}.

\paragraph{\RequiredFocusedInspection{}.}
The \DetailView{} and corresponding eyes, nose, and mouth crops were available. For each candidate, the \ScreeningStage{} controls remained disabled until the participant opened that candidate's \DetailView{} and at least one facial region. Participants chose which region to open and could inspect additional regions. 
Requiring participants to open a facial region before responding is a simple way to increase observable interaction with the inspection support while leaving the candidate evidence and decision task unchanged. This gating operationalized \RequiredFocusedInspection{} as a bounded cognitive-forcing intervention \citep{bucincaTrustThinkCognitive2021,dejongCognitiveForcingBetter2025}.
The requirement ensured that participants opened a facial region. How carefully they compared the regions remained unobserved.

\paragraph{\OptionalFocusedInspection{}.}
Participants received the same \DetailView{} and facial regions, but could submit every \ScreeningJudgment{} without using them.
Within this condition, inspection was self-selected, so analyses of voluntary use are associational. Comparisons across conditions evaluate the interface variants.

Separating the conditions between participants avoids direct learning and carryover between interface variants.
Across conditions, focused inspection was unavailable, mandatory, or optional.

\subsection{Cases and Stimuli}

Each participant completed one of three constructed sets containing nine regular cases: Three \ClearCase{}, three \AmbiguousCase{}, and three \AbsentFiveCase{}. Case type therefore varied within participants while the interface condition varied between participants. In \ClearCase{} cases, the true identity was displayed at rank~1 and was visually well separated. In \AmbiguousCase{} cases, the true identity was displayed but competed with plausible alternatives. In \AbsentFiveCase{} cases, the true identity existed in the reference database but was not among the displayed five.

Three cases per type provide balanced exposure for comparing the interface conditions within each evidential situation while keeping the unmoderated task manageable. This equal allocation was chosen for experimental comparison rather than to represent the prevalence of these situations in operational searches. Rotating three sets broadens the overall sample to 27 regular cases without requiring participants to evaluate them all.

The technical retrieval and case-construction criteria are reported in Section~\ref{sec:testbed}. For the experiment, the three sets were matched in structure, manually inspected by all authors for visible gender presentation and ethnic diversity, and constructed without repeated probe or candidate identities within a set. While this does not make the stimuli demographically representative, it prevents one assigned set from systematically containing a visibly narrower composition than another.

\subsection{Matched Independent-Review Assignment}

Participants were paired within each interface condition. Reviewer~A and Reviewer~B received the same case set in the same case order, completed it separately, and could neither communicate nor see the other reviewer's decisions.

To balance case sets and orders across conditions, we linked one pair from each condition into a \emph{pair triplet}. The three pairs in a triplet received the same case set and order, whereas set and order could differ across triplets. Participation was mutually exclusive across the condition-specific studies, so each triplet comprised six different participants.

We reconstructed \emph{\ExactTwoPersonConfirmation{}} retrospectively from the two independently recorded \ReviewOutcomes{}: A candidate counts as confirmed only when both reviewers select that identical candidate. If both reviewers rejected the list, we classified the outcome as \JointListRejection{}. 

\subsection{Participant Flow and Tutorial}

After consent, participants completed a tutorial for their assigned interface before entering the regular task.
They had to pass a comprehension and attention check before starting the main task.

The tutorial used the same \ProbeIntake{}, \ScreeningStage{}, and \ReviewStage{} interface as the main task. 
A checklist and current-task bar guided participants through the required steps. A \ContextualHelpCard{} described the current task and highlighted the relevant interface elements. To support task engagement \citep{motivation_matter}, it also explained why each step mattered.
Appendix Figure~\ref{fig:study-interface-tutorial-overview} shows the tutorial screen.
After the tutorial, participants completed nine regular cases and one embedded attention-check case. We used the attention-check case to detect inattentive responding and excluded it from our analyses.
An optional demographic questionnaire followed the assessment.
Compensation did not depend on facial-recognition accuracy.

\paragraph{Pre-study interface check.}
Before the \Prolific{} deployment, 16 convenience participants completed nine cases to check system stability, tutorial clarity, and data capture. Fatigue emerged as a concern during this check, so we moved the optional demographic questionnaire to the end of the study. This pre-study is excluded from the reported sample and results.

\subsection{Recruitment and Participant Pool}

Eligibility required residence in the UK or US, English as a first language, and a \Prolific{} approval rate of at least $99\%$. These settings ensured careful completion of a lengthy, instruction-intensive task without live moderation. Participants were compensated at \pounds 12 per hour, based on condition-specific pre-study completion times: 17~minutes for \OverviewOnly{}, 23~minutes for \OptionalFocusedInspection{}, and 31~minutes for \RequiredFocusedInspection{}.

This predominantly non-specialist sample was motivated by the expansion of the German Federal Criminal Police Office's Facial Recognition System (GES) beyond centralized expert units \citep{BKA_GES}.
Our practitioner consultation corroborated candidate-list access by investigators beyond dedicated facial-comparison specialists. Standardized onboarding allowed us to examine how these participants respond to interface and case conditions under a common introduction to the task.

For each condition, recruitment continued until $100$ participants met all prespecified tutorial, attention, timing, and validity criteria to form 50 complete independent-review pairs. The final analytical sample comprised $N=300$ participants ($n=100$ per condition). The pool was heterogeneous in age, gender, and education, with 94.3\% reporting no prior face-comparison training. Appendix~\ref{app:participant-pool} provides full participant characteristics and validity rules.

\section{Results}
\label{sec:results}

\newsavebox{\ResultsTableBox}

\begin{table*}[t]
  \centering
  \small
  \caption{Study design and observed screening, review, and pair outcomes by interface condition and case type.}
  \Description{Three rows at the top summarize what varied between and within participants, what was held constant across conditions, and which measures were recorded or derived. The rows below group observed percentages by individual screening, individual review, and paired assessment. Each outcome is defined in the first column. Rows give a case type and percentages for Overview Only, Optional Inspection, and Mandatory Inspection. The final column links to the corresponding appendix table and names the test family where applicable.}
  \label{tab:observed-outcomes}
  \begin{lrbox}{\ResultsTableBox}
  \begin{tabular}{@{}llcccl@{}}
    \midrule
    
    Outcome & Case type & \begin{tabular}[c]{@{}c@{}}Overview\\Only\end{tabular} & \begin{tabular}[c]{@{}c@{}}Optional\\Inspection\end{tabular} & \begin{tabular}[c]{@{}c@{}}Mandatory\\Inspection\end{tabular} & Appendix~\ref{app:statistical-reference} \\
    \midrule

    \noalign{\bigskip}
    
    & \multicolumn{5}{c}{\textbf{Individual screening}} \\
    \noalign{\smallskip}
    \cmidrule(lr){2-6}
    \noalign{\smallskip}
    
    Lead preservation & \ClearCase{} & 99.3\% & 99.3\% & 99.0\% & Table~\ref{tab:statistical-reference-individual}, F1 \\
    \par{\footnotesize * True candidate marked as \emph{likely same person}.\par} & \AmbiguousCase{} & 32.7\% & 28.7\% & 24.0\% & Table~\ref{tab:statistical-reference-individual}, F2 \\

    \noalign{\bigskip}
    
    Distractor retention & \AmbiguousCase{} & 28.3\% & 22.9\% & 24.7\% & Table~\ref{tab:statistical-reference-individual}, F3 \\
    \par{\footnotesize * Non-matching candidate marked as \emph{likely same person}.\par} & \AbsentFiveCase{} & 29.0\% & 22.9\% & 23.6\% & Table~\ref{tab:statistical-reference-individual}, F4 \\

    \noalign{\medskip}

    & \multicolumn{5}{c}{\textbf{Individual review}} \\
    \noalign{\smallskip}
    \cmidrule(lr){2-6}
    \noalign{\smallskip}

    True candidate selected & \ClearCase{} & 96.7\% & 96.7\% & 91.7\% & Table~\ref{tab:statistical-reference-individual}, F5 \\
    \par{\footnotesize * Selected candidate matched the probe identity.\par} & \AmbiguousCase{} & 21.3\% & 17.0\% & 12.7\% & Table~\ref{tab:statistical-reference-individual}, F6 \\

    \noalign{\bigskip}
    
    List correctly rejected & \AbsentFiveCase{} & 15.3\% & 26.7\% & 23.7\% & Table~\ref{tab:statistical-reference-individual}, F7 \\
    \par{\footnotesize * All five candidates rejected when the target was absent.\par} & & & & & \\
    
    & \multicolumn{5}{c}{\textbf{Paired assessments}} \\
    \noalign{\smallskip}
    \cmidrule(lr){2-6}
    \noalign{\smallskip}

    Shared distractor retention & \AmbiguousCase{} & 40.7\% & 27.3\% & 40.0\% & Table~\ref{tab:statistical-reference-optional}, F14 \\
    \par{\footnotesize * Both reviewers marked the same distractor as \emph{likely same person}.\par} & \AbsentFiveCase{} & 46.0\% & 30.7\% & 31.3\% & Table~\ref{tab:statistical-reference-optional}, F15 \\

    \noalign{\bigskip}
    
    \CorrectConfirmationCap{} & \ClearCase{} & 93.3\% & 93.3\% & 84.0\% & Table~\ref{tab:statistical-reference-optional}, F16 \\
    \par{\footnotesize * Both reviewers selected the true candidate.\par} & \AmbiguousCase{} & 8.0\% & 5.3\% & 2.7\% & Table~\ref{tab:statistical-reference-optional}, F17 \\

    \noalign{\bigskip}
    
    \FalseConfirmationCap{} & \AmbiguousCase{} & 20.7\% & 18.0\% & 26.7\% & Table~\ref{tab:statistical-reference-optional}, F18 \\
    \par{\footnotesize * Both reviewers selected the same wrong candidate.\par} & \AbsentFiveCase{} & 21.3\% & 13.3\% & 17.3\% & Table~\ref{tab:statistical-reference-optional}, F19 \\

    \noalign{\bigskip}
    
    \JointListRejectionCap{} & \AbsentFiveCase{} & 2.0\% & 7.3\% & 6.0\% & --- \\
    \par{\footnotesize * Both reviewers rejected the entire list.\par} & & & & & \\

    \noalign{\medskip}
    
    \NoConsensusCap{} & \ClearCase{} & 6.7\% & 6.7\% & 16.0\% & Table~\ref{tab:statistical-reference-optional}, F20 \\
    \par{\footnotesize * Reviewers selected different candidates,\par} & \AmbiguousCase{} & 68.0\% & 70.0\% & 68.0\% & Table~\ref{tab:statistical-reference-optional}, F21 \\
    \par{\footnotesize \ \ or only one rejected the list.\par}& \AbsentFiveCase{} & 76.7\% & 79.3\% & 76.7\% & Table~\ref{tab:statistical-reference-optional}, F22 \\

    \noalign{\medskip}
    
    \bottomrule
  \end{tabular}
  \end{lrbox}

  \begin{minipage}{\wd\ResultsTableBox}
  \begin{tabular}{@{}llcccl@{}}
    \toprule
    \multicolumn{6}{@{}p{\linewidth}@{}}{\raggedright\textbf{Varied.} Interface condition varied between participants (\emph{\OverviewOnly{}}, \emph{\OptionalFocusedInspection{}}, \emph{\RequiredFocusedInspection{}}). Case type varied within participants (\emph{\ClearCase{}}, \emph{\AmbiguousCase{}}, \emph{\AbsentFiveCase{}}).} \\
    \addlinespace[2pt]
    \multicolumn{6}{@{}p{\linewidth}@{}}{\raggedright\textbf{Held constant.} Within each matched triplet, all three conditions used the same cases, ranked lists, and case order. Decision wording and the confidence scale were the same across conditions.} \\
    \addlinespace[2pt]
    \multicolumn{6}{@{}p{\linewidth}@{}}{\raggedright\textbf{Measured and derived.} We recorded \ScreeningJudgments{}, \ReviewOutcomes{}, confidence, inspection use, and screening time. Pair outcomes were derived from independently recorded \ReviewOutcomes{}.} \\
  \end{tabular}

  \par\smallskip
  \noindent\usebox{\ResultsTableBox}
  
  \par\medskip
  \parbox{\linewidth}{\raggedright\footnotesize
    Each condition contributed $300$ participant--cases and $150$ pair--cases per case type.
    Individual distractor retention uses distractor judgments as the denominator ($1{,}200$ for \AmbiguousCase{} and $1{,}500$ for \AbsentFiveCase{} per condition).
    Pooled rates reflect the balanced study case mix. Operational error rates and workload depend on the case mix and procedures in practice.
    Appendix~\ref{app:statistical-reference} reports model-based contrasts, pointwise $95\%$ confidence intervals, and unadjusted and Holm-adjusted $p$-values for the listed families.
    The dash indicates that no inferential test is reported. The table reports selected measures: percentages within a case type and condition need not sum to $100\%$.}
  \end{minipage}
\end{table*}

Throughout the remainder of the paper, a \emph{case} is one probe with its ranked list of five candidates.
A participant's \emph{Screening set} contains the candidates they marked as \emph{likely same person}. The subsequent \ReviewOutcome{} is either one \CandidateSelection{} or a \ListRejection{}. \ReviewCorrectness{} indicates whether a participant selected the true candidate in \ClearCase{} or \AmbiguousCase{}, or rejected the list in \AbsentFiveCase{}.
Table~\ref{tab:observed-outcomes} summarizes the study design and defines the outcomes alongside their observed rates by interface condition and case type.

Our exploratory comparisons emphasize effect sizes and uncertainty within each case type. Counts and proportions in the text are observed unless identified as model-based estimates. We report model-based probability contrasts in percentage points (pp) with pointwise $95\%$ confidence intervals (CIs). Appendix~\ref{app:statistical-reference} reports the model specifications, test families, unadjusted and Holm-adjusted $p$-values where applicable. We use Holm adjustment as a sensitivity analysis within each test family.

\subsection{\OverviewOnly{}: Where Human Oversight Already Broke Down}

\subsubsection{Performance differed across \ClearCase{}, \AmbiguousCase{}, and \AbsentFiveCase{} cases}

We first use \OverviewOnly{} to examine how screening performance varied by case type (RQ1) and to establish a baseline for comparison.
Reviewers marked the true candidate as plausible in $99.3\%$ of \ClearCase{} participant--cases and $32.7\%$ of \AmbiguousCase{} participant--cases.
In \AbsentFiveCase{}, reviewers marked $29.0\%$ of distractors as plausible (\emph{Lead preservation} and \emph{Distractor retention}, Table~\ref{tab:observed-outcomes}).
The gap between \ClearCase{} and \AmbiguousCase{} carried into the final choice. When none of the five candidates matched the probe, reviewers correctly rejected the list in only $15.3\%$ of cases (\emph{True candidate selected} and \emph{List correctly rejected}, Table~\ref{tab:observed-outcomes}).
Figure~\ref{fig:baseline-accuracy-pathways}A--B shows the observed and model-estimated rates of lead preservation and \ReviewCorrectness{}.

\subsubsection{True candidates judged implausible during \ScreeningStage{} were rarely selected during \ReviewStage{}}

This case-type asymmetry emerged before the final decision.
Across all three case types, the most common pathway was a non-empty \ScreeningStage{} set followed by a candidate selection. In \AbsentFiveCase{}, all retained candidates were distractors, yet this pathway accounted for $82.7\%$ of cases (Figure~\ref{fig:baseline-accuracy-pathways}C).
Recovery was rare in \AmbiguousCase{} participant--cases. When reviewers marked the true candidate as \emph{likely different person} during \ScreeningStage{}, they selected that candidate in only $3$ of $202$ subsequent \ReviewOutcomes{}. In \AbsentFiveCase{}, $159$ of the $254$ wrong selections went to candidates ranked first or second (Figure~\ref{fig:baseline-accuracy-pathways}C).

\subsection{\FocusedInspectionTitle{} Shifted Decisions Toward Rejection}

Against this baseline, \FocusedInspection{} shifted decisions toward rejection, with different consequences depending on whether the true candidate was present (RQ2). Under \RequiredFocusedInspection{}, participants opened more than one facial region before their first \ScreeningJudgment{} in $82.6\%$ of the $4{,}500$ candidate assessments and all three regions in $72.8\%$.
During \ScreeningStage{}, participants in \RequiredFocusedInspection{} kept the true candidate in $24.0\%$ of \AmbiguousCase{} assessments, compared with $32.7\%$ in \OverviewOnly{}. For \AbsentFiveCase{}, both inspection conditions reduced the proportion of distractors marked as plausible relative to \OverviewOnly{} (\emph{Lead preservation} and \emph{Distractor retention}, Table~\ref{tab:observed-outcomes}). For \AmbiguousCase{}, the model-adjusted difference in keeping the true candidate under \RequiredFocusedInspection{} relative to \OverviewOnly{} was $-9.2$~pp (95\% CI [$-16.9$, $-1.6$], Holm-adjusted $p=.055$).

\begin{figure*}[pt]
  \centering
  \includegraphics[width=\linewidth]{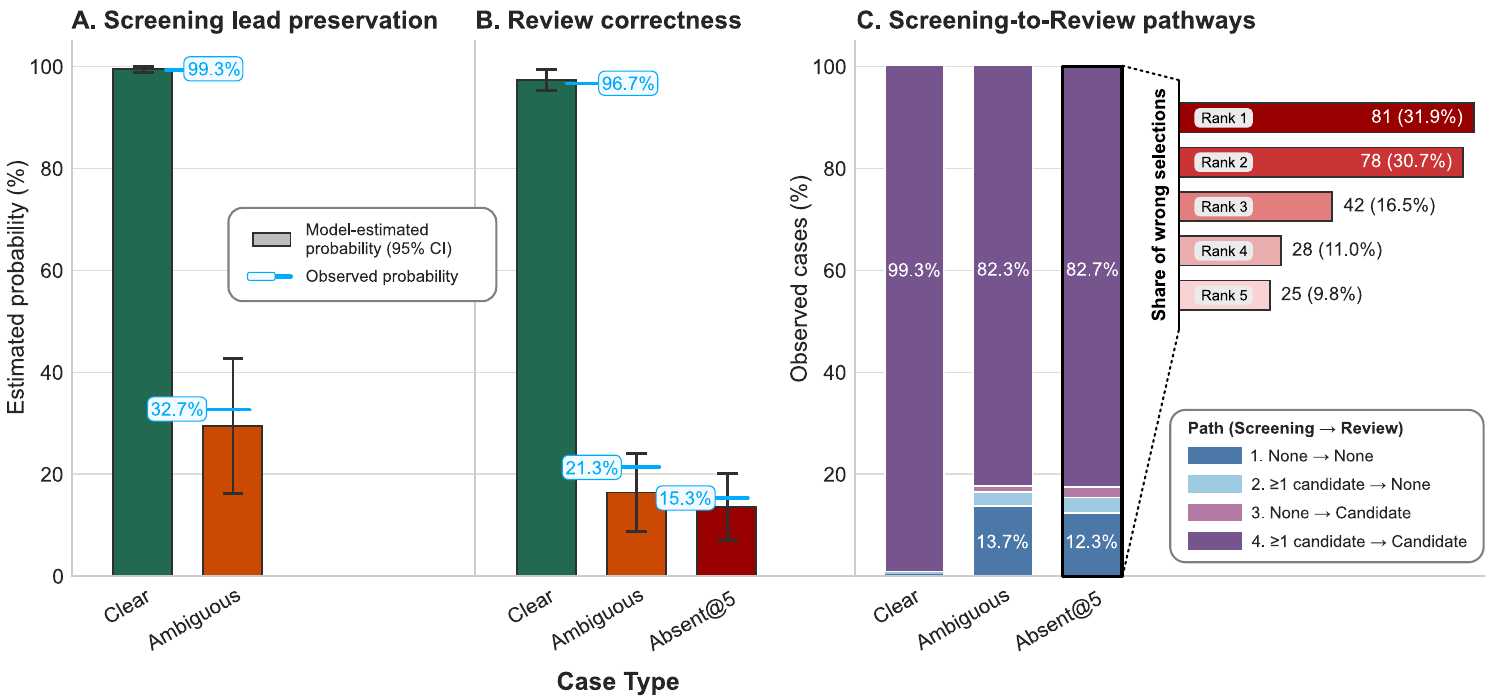}
  \caption{\OverviewOnly{} performance by case type. A--B show lead preservation and \ReviewCorrectness{}. Bars show model-adjusted probabilities with $95\%$ CIs, and blue marks show observed proportions. C shows Screening-to-Review pathways, with an inset showing the ranks of wrong selections in \AbsentFiveCase{} cases.}
  \Description{Three panels summarize Overview Only performance by case type. Panel A is a bar chart of estimated screening lead-preservation probability with 95-percent confidence intervals and blue observed-probability marks. Observed preservation is 99.3 percent for Clear and 32.7 percent for Ambiguous cases. Panel B uses the same encoding for review correctness, with observed values of 96.7 percent for Clear, 21.3 percent for Ambiguous, and 15.3 percent for Absent@5. Panel C contains three 100-percent stacked bars for screening-to-review pathways. A non-empty screening set followed by candidate selection accounts for 99.3 percent of Clear, 82.3 percent of Ambiguous, and 82.7 percent of Absent@5 cases. Empty-set pathways account for visible minority shares in the two difficult case types, including 13.7 percent of Ambiguous and 12.3 percent of Absent@5 cases ending with list rejection after an empty screening set. An inset expands the 254 Absent@5 wrong candidate selections by rank: Rank~1 has 81 selections or 31.9 percent, rank~2 has 78 or 30.7 percent, rank~3 has 42 or 16.5 percent, rank~4 has 28 or 11.0 percent, and rank~5 has 25 or 9.8 percent.}
  \label{fig:baseline-accuracy-pathways}

  \vspace{2em}

  \includegraphics[width=\linewidth]{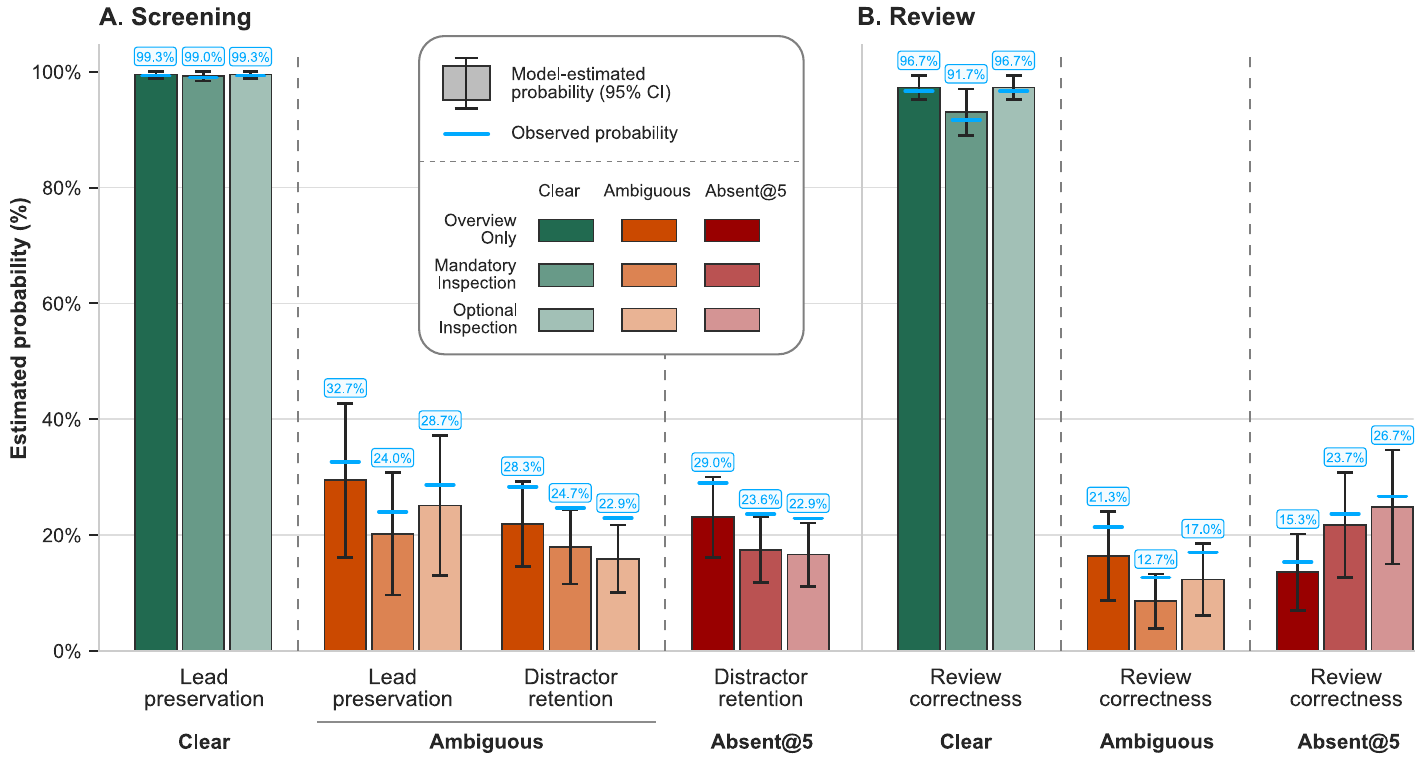}
  \caption{Individual outcomes by interface condition. A shows lead preservation and distractor retention during \ScreeningStage{}. B shows \ReviewCorrectness{}. Bars show model-adjusted probabilities with $95\%$ CIs, and blue marks and labels show observed proportions.}
  \Description{Two grouped bar charts compare Overview Only, Mandatory Inspection, and Optional Inspection, in that order within each group. All bars rise from zero on a shared percentage scale. Bars show model-adjusted probabilities with 95-percent confidence intervals, and blue horizontal marks and labels show observed percentages. Panel A shows four screening groups: lead preservation for Clear and Ambiguous, followed by distractor retention for Ambiguous and Absent@5. The two Ambiguous groups share a case-type label. In condition order, observed lead preservation is 99.3, 99.0, and 99.3 percent for Clear and 32.7, 24.0, and 28.7 percent for Ambiguous. Observed distractor retention is 28.3, 24.7, and 22.9 percent for Ambiguous and 29.0, 23.6, and 22.9 percent for Absent@5. Panel B shows review correctness: selecting the true candidate for Clear and Ambiguous, or rejecting the list for Absent@5. Observed correctness is 96.7, 91.7, and 96.7 percent for Clear, 21.3, 12.7, and 17.0 percent for Ambiguous, and 15.3, 23.7, and 26.7 percent for Absent@5.}
  \label{fig:focused-inspection-accuracy}
\end{figure*}

The same trade-off carried into the \ReviewOutcomes{} (Figure~\ref{fig:focused-inspection-accuracy}).
Participants selected the true candidate less often under \RequiredFocusedInspection{} than under \OverviewOnly{} in both \ClearCase{} and \AmbiguousCase{}. In \AmbiguousCase{}, the observed rate fell from $21.3\%$ to $12.7\%$ (\emph{True candidate selected}, Table~\ref{tab:observed-outcomes}).
The model-adjusted difference for \AmbiguousCase{} was $-7.8$~pp (95\% CI [$-13.7$, $-2.0$], Holm-adjusted $p=.026$). The corresponding \ClearCase{} contrast was sensitive to Holm adjustment (F5--F6 in Appendix Table~\ref{tab:statistical-reference-individual}).
In \AbsentFiveCase{}, correct decisions increased from $15.3\%$ under \OverviewOnly{} to $23.7\%$ under \RequiredFocusedInspection{} and $26.7\%$ under \OptionalFocusedInspection{} (\emph{List correctly rejected}, Table~\ref{tab:observed-outcomes}). The model-adjusted difference for \RequiredFocusedInspection{} relative to \OverviewOnly{} was $+8.1$~pp (95\% CI [$+1.5$, $+14.8$], Holm-adjusted $p=.033$). The \OptionalFocusedInspection{} contrast with \OverviewOnly{} also remained evident after Holm adjustment (F7 in Appendix~Table~\ref{tab:statistical-reference-individual}).

\begin{figure*}[t]
  \centering
  \includegraphics[width=\linewidth]{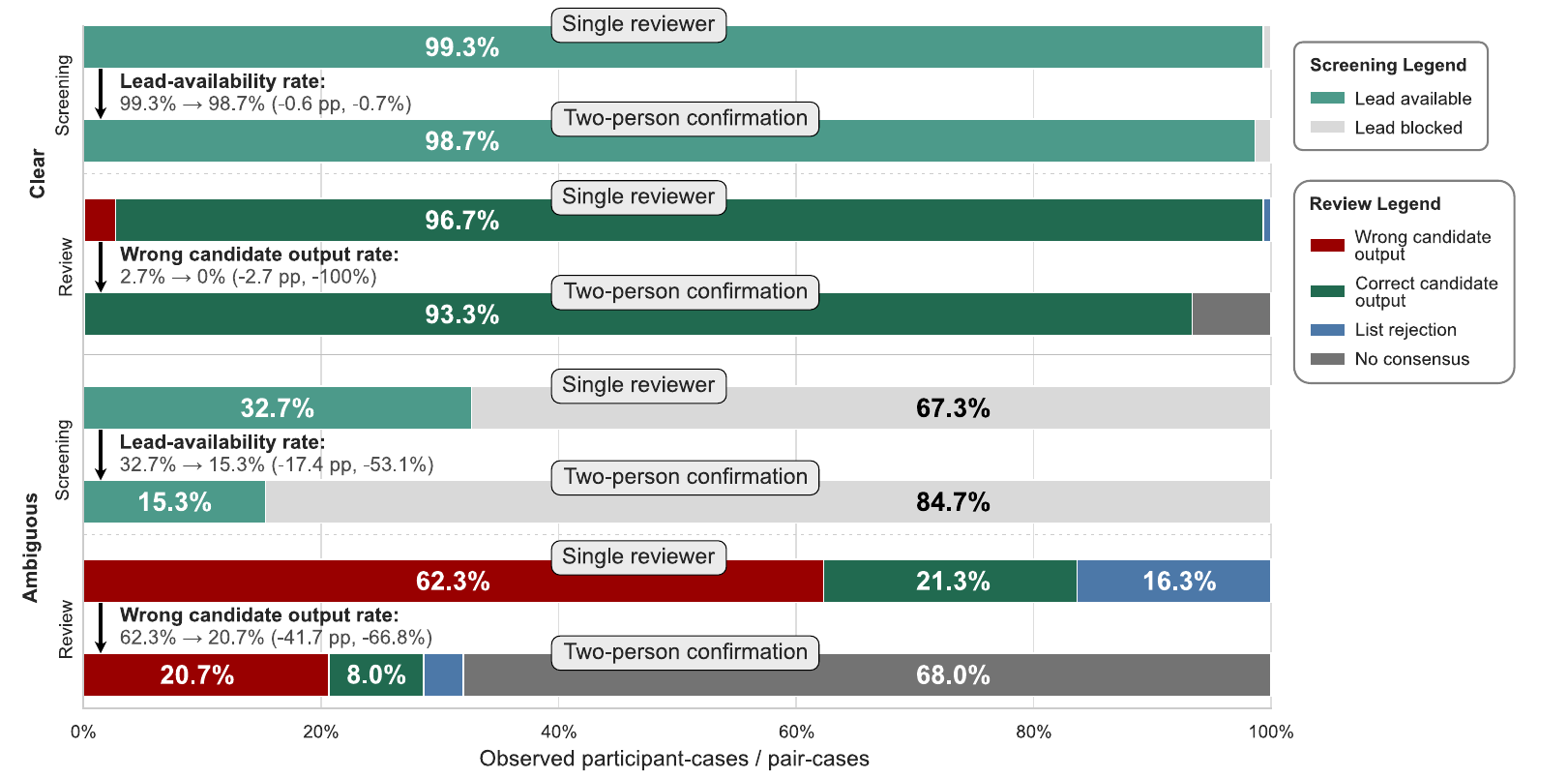}
  \caption{Observed \OverviewOnly{} outcomes for individuals and pairs in \ClearCase{} and \AmbiguousCase{} cases. A true lead remains available after \ScreeningStage{} if retained by the individual reviewer or both paired reviewers. Candidate output denotes an individual's selection or both reviewers selecting the same candidate. It is correct for the true candidate and wrong for a distractor.}
  \Description{Horizontal stacked bars compare single reviewers with pairs for Screening and Review in Clear and Ambiguous cases. In Clear cases, true-lead availability falls from 99.3 to 98.7 percent. Correct candidate output changes from 96.7 to 93.3 percent, wrong candidate output falls from 2.7 to zero percent, and 6.7 percent of pairs reach no consensus. In Ambiguous cases, true-lead availability falls from 32.7 to 15.3 percent. Single-reviewer outcomes are 62.3 percent wrong candidate selection, 21.3 percent correct candidate selection, and 16.3 percent list rejection. Pair outcomes are 20.7 percent false confirmation, 8.0 percent correct confirmation, a small joint-list-rejection share, and 68.0 percent no consensus. Arrows annotate the percentage-point and relative changes in true-lead availability and wrong candidate output.}
  \label{fig:baseline-confirmation}
\end{figure*}

\begin{figure}[t]
    \centering
    \includegraphics[width=\linewidth]{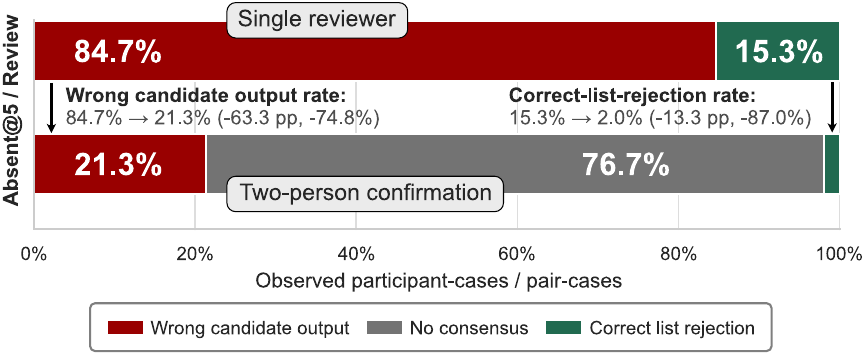}
    \caption{Observed \OverviewOnly{} individual and pair outcomes in \AbsentFiveCase{} cases. Wrong candidate output (red) denotes an individual's wrong selection or both reviewers selecting the same wrong candidate. Correct list rejection (green) denotes individual or joint rejection of the list.}
    \Description{Two horizontal stacked bars compare individual and pair outcomes for Absent@5 cases. The upper bar shows 84.7 percent wrong candidate selections in red and 15.3 percent correct list rejections in green for single reviewers. The lower bar shows 21.3 percent false confirmations in red, 76.7 percent no consensus in gray, and 2.0 percent correct joint list rejections in green for pairs. Arrows annotate the percentage-point and relative changes in wrong candidate output and correct list rejection.}
    \label{fig:baseline-confirmation-b}
\end{figure}

\begin{figure*}[t]
  \centering
  \includegraphics[width=\linewidth]{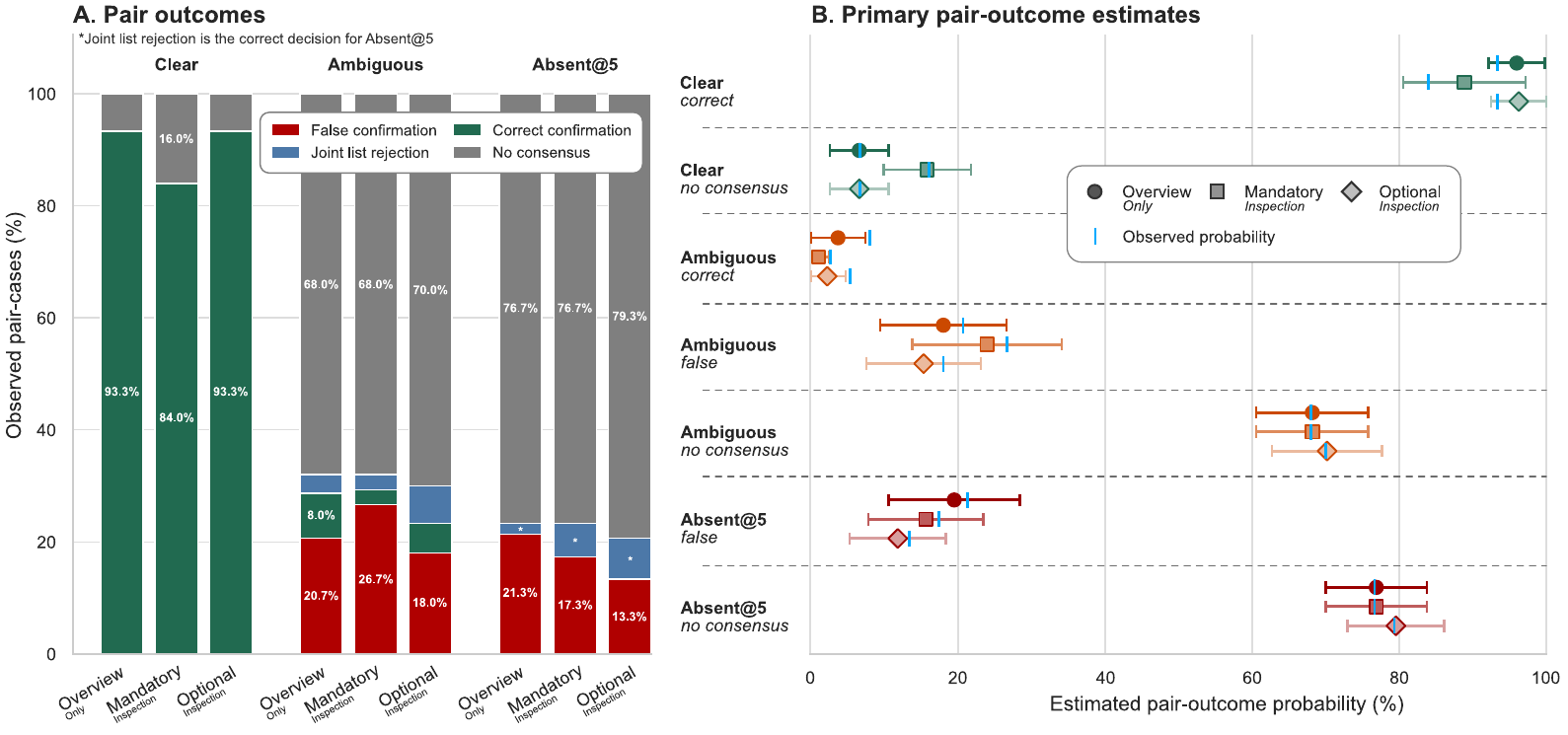}
  \caption{\ExactTwoPersonConfirmationCap{} outcomes by interface condition and case type. A shows observed outcome distributions. B shows model-adjusted probabilities with $95\%$ CIs and observed proportions. Asterisks mark correct joint list rejections in \AbsentFiveCase{} cases.}
  \Description{Two panels compare pair outcomes for Overview Only, Mandatory Inspection, and Optional Inspection. Panel A contains nine 100-percent stacked bars, three conditions within each case type. Clear bars are dominated by correct confirmation at 93.3, 84.0, and 93.3 percent, with no consensus at 6.7, 16.0, and 6.7 percent. Ambiguous bars are dominated by no consensus at 68.0, 68.0, and 70.0 percent. Their false-confirmation shares are 20.7, 26.7, and 18.0 percent, with smaller correct-confirmation and joint-list-rejection shares. Absent@5 bars show false confirmation at 21.3, 17.3, and 13.3 percent and no consensus at 76.7, 76.7, and 79.3 percent. Small blue segments marked by asterisks represent correct joint list rejection. Panel B is a dot-and-whisker plot of model-adjusted probabilities with observed values marked by short blue lines. Rows show Clear correct confirmation and no consensus, Ambiguous correct confirmation, false confirmation, and no consensus, and Absent@5 false confirmation and no consensus. Circles, squares, and diamonds represent the three conditions.}
  \label{fig:focused-inspection-confirmation}
\end{figure*}

\subsection{\OptionalFocusedInspection{} Was Selective, Rank-Oriented, and Costly}

The \OptionalFocusedInspectionShort{} condition showed how participants used the added inspection opportunity when it was not required.
They inspected all five candidates in $30.0\%$ of \ClearCase{} assessments and about $40$--$42\%$ of difficult assessments (\AmbiguousCase{} and \AbsentFiveCase{}). Even in difficult cases, participants opened no facial region in about $27$--$29\%$ of assessments (Appendix Figure~\ref{fig:optional-patch-use}).

Use also followed the system-generated ranking.
Participants opened facial regions more often for higher-ranked candidates, and distractors whose regions were opened were more often marked as plausible.
Participants chose which candidates to inspect, so difficult or already plausible candidates may have drawn more attention. With full-list inspection, model-estimated screening times were $2.30$ to $3.08$ times as long as with no inspection. The analysis showed no clear association between inspection coverage and \ReviewCorrectness{} (F8--F13 in Appendix Table~\ref{tab:statistical-reference-optional}). The models estimated these two associations separately, leaving open whether more time spent screening was associated with higher \ReviewCorrectness{}.

\subsection{\ExactTwoPersonConfirmationTitle{} Contained But Did Not Correct Error}

\subsubsection{\ExactTwoPersonConfirmationTitle{} contained outputs primarily through \NoConsensus{}}

We next consider what exact agreement between two independent reviewers would allow to progress (RQ3). Under \OverviewOnly{}, $93.3\%$ of \ClearCase{} pairs confirmed the true candidate. In \AmbiguousCase{}, $62.3\%$ of individual reviews selected a wrong candidate and $20.7\%$ of pairs confirmed one. In \AbsentFiveCase{}, most pairs reached different decisions ($76.7\%$), and only $2.0\%$ jointly rejected the list (\emph{\CorrectConfirmationCap{}}, \emph{\FalseConfirmationCap{}}, \emph{\NoConsensusCap{}}, and \emph{\JointListRejectionCap{}}, Table~\ref{tab:observed-outcomes}). Figures~\ref{fig:baseline-confirmation} and~\ref{fig:baseline-confirmation-b} compare the full distributions of individual and paired decisions.

This filtering was substantial but selective. When at least one reviewer selected a wrong candidate in a difficult case, the rule withheld a \FalseConfirmation{} in roughly three quarters of those pair--cases, but it also withheld valid leads. Of the $52$ \AmbiguousCase{} pair--cases in which at least one reviewer selected the true candidate, only $12$ resulted in correct confirmation. When at least one reviewer had marked the true candidate as \emph{likely different person}, only $1$ of $127$ pair--cases resulted in correct confirmation.

\subsubsection{\RequiredFocusedInspection{} increased disagreement in \ClearCase{} cases}

Pair-level screening showed less overlap in which distractors reviewers retained under focused inspection. In \AbsentFiveCase{}, both reviewers marked at least one identical distractor as plausible in $46.0\%$ of \OverviewOnly{} pair--cases and about $31\%$ in each inspection condition (\emph{Shared distractor retention}, Table~\ref{tab:observed-outcomes}). Both contrasts with \OverviewOnly{} remained evident after Holm adjustment. The corresponding \OptionalFocusedInspection{} contrast in \AmbiguousCase{} was sensitive to the adjustment (F14--F15 in Appendix Table~\ref{tab:statistical-reference-optional}).

Final pair outcomes in difficult cases were dominated by disagreement, and some pairs still confirmed the same wrong candidate (Figure~\ref{fig:focused-inspection-confirmation}). The comparisons showed no clear difference between conditions in either outcome for these cases (\emph{\NoConsensusCap{}} and \emph{\FalseConfirmationCap{}}, Table~\ref{tab:observed-outcomes}).

The clearest pair-level condition effect was instead a cost in \ClearCase{}.
Pairs reached different decisions in $16.0\%$ of cases under \RequiredFocusedInspection{} and $6.7\%$ under either other condition (\emph{\NoConsensusCap{}}, Table~\ref{tab:observed-outcomes}).
The model-adjusted difference was $+9.2$~pp relative to either condition (95\% CI [$2.2$, $16.3$], Holm-adjusted $p=.032$).

\subsection{Errors Despite High Confidence}

We next ask whether confidence distinguished the errors that remained.
Of the $1{,}450$ incorrect individual decisions in \AmbiguousCase{} and \AbsentFiveCase{}, $565$ ($39.0\%$) received confidence ratings of at least $80$ out of $100$. Both reviewers reported confidence of at least $80$ in $28$ of the $176$ pair--cases in which they confirmed the same wrong candidate.

In \AbsentFiveCase{}, model-adjusted mean confidence under \RequiredFocusedInspection{} was $5.88$ points higher than under \OverviewOnly{} (95\% CI [$1.90$, $9.86$]) and was also higher than under \OptionalFocusedInspection{}. Within each of the three conditions, model-adjusted mean confidence was $7.05$--$7.28$ points higher for correct list rejections than for incorrect candidate selections. Estimated differences in this gap between conditions were close to zero (Appendix Table~\ref{tab:statistical-reference-confidence}). High confidence therefore coexisted with difficult individual errors and shared \FalseConfirmations{}.

\subsection{Reviewer Choices Aligned with AI Rankings}

Finally, human choices remained aligned with the system-generated prioritization.
In difficult cases, higher similarity scores were associated with higher odds of keeping a candidate in the \ScreeningStage{} set.
Among distractors, each one-position improvement in rank was associated with higher odds of \CandidateSelection{} (model-estimated odds ratios of $1.32$--$1.49$ in \AmbiguousCase{} and $1.36$--$1.56$ in \AbsentFiveCase{} across conditions).
The comparisons showed no clear difference in these slopes between conditions. Rank and score were strongly correlated (Spearman $\rho=.71$--$.93$ across case types), and their presentation was held constant across conditions. The models therefore describe behavioral alignment with the ranked lists (Appendix Figure~\ref{fig:shared-ai-prioritization} and Appendix Tables~\ref{tab:statistical-reference-optional} and~\ref{tab:statistical-reference-alignment}).

The pair outcomes show why this alignment matters procedurally.
Across all conditions and difficult cases, $124$ of $176$ \FalseConfirmations{} ($70.5\%$) involved a candidate ranked first or second.
A conditional permutation benchmark found no clear excess agreement beyond what would be expected from the reviewers' observed choice distributions for the same case and condition.
\section{Discussion}
\label{sec:discussion}

Our findings show how interface and procedural design shape formally required safeguards in AI-assisted candidate assessment.
We discuss path dependence, mandatory interaction, evidence coupling, and the distinction between containing and resolving error before deriving implications for operational practice.

\subsection{Early Screening Decisions Make Oversight Path-Dependent}

Differences between case types emerged before the final decision (RQ1).
Reviewers retained the true candidate much more often in \ClearCase{} than in \AmbiguousCase{} and often retained distractors when the true candidate was absent.
With all five candidates still selectable during \ReviewStage{}, reviewers rarely chose a true candidate they had marked as \emph{likely different person}.

Extending candidate-list research~\citep{white_2015_candidate_lists,heyer_2018_candidate_lists}, we identify early candidate exclusion as a mechanism through which human assessment changes the performance of an AI-structured search process.
This also refines appropriate-reliance accounts in the literature~\citep{schemmer_2023_appropriate_reliance,schoeffer_2025_ai_reliance_decision_quality,eckhardt_AoR,guo_Aor}: In our study, reviewers did not assess a categorical recommendation after first reaching an unaided judgment.
Instead, they made decisions within a candidate set whose membership, ranking, and scores were produced by the retrieval pipeline.

This path dependence has implications for both candidate-assess\-ment interface design and experiment design.
Candidate-assessment interfaces and workflows should keep candidate-level exclusions visible and auditable, treat complete \ListRejection{} as a first-class outcome, and support realistic reconsideration of earlier judgments.
Otherwise, reviewers may carry an erroneous \ScreeningStage{} judgment into their final decision.

For experiment design, evaluations should reflect the practically relevant decision pathway rather than isolate only the final choice, and should include cases in which retrieval is ambiguous or misleading.
High average accuracy on \ClearCase{} cases alone cannot establish human--AI complementarity where oversight is expected to compensate for system limitations \citep{hemmerComplementarityHumanAICollaboration2025}.

\subsection{Focused Inspection Did Not Consistently Improve Accuracy}

In \AbsentFiveCase{} cases, participants correctly rejected more lists under both inspection conditions than under \OverviewOnly{}. In \AmbiguousCase{} cases, participants selected the true candidate less often under \RequiredFocusedInspection{} than under \OverviewOnly{} (RQ2). \RequiredFocusedInspection{} required participants to open at least one facial region before judging each candidate. The logs show which regions they opened, but how carefully they compared them remains~unknown.

Under \OptionalFocusedInspection{}, participants inspected more candidates in difficult cases (\AmbiguousCase{} and \AbsentFiveCase{}) and opened facial regions more often for higher-ranked candidates.
Screening took longer with full list inspection, and inspection coverage showed no clear association with \ReviewCorrectness{}. Because participants chose what to inspect, candidates that already seemed plausible or difficult to judge may have drawn more attention.

Prior work shows that cognitive forcing can reduce overreliance while adding usability costs or reducing reliance on correct advice \citep{bucincaTrustThinkCognitive2021,dejongCognitiveForcingBetter2025}.
In face matching, delaying or selectively presenting AI advice can similarly change reliance patterns without improving performance \citep{Kokje2026}.
Our findings extend this literature by documenting a shift toward rejection under a forcing constraint within an AI-ranked candidate list, without a consistent improvement in correctness.
Evaluations should thus assess changes in decisions across case types and measure engagement separately from completion.

\subsection{Independent Reviewers Remained Coupled Through Shared Evidence}

Requiring exact agreement held back many divergent decisions, including valid leads selected by only one reviewer, and left most difficult cases unresolved.
Some pairs still confirmed the same wrong candidate (RQ3).
Prior work on redundant oversight shows that shared responsibility can reduce the effort each reviewer invests in verification~\citep{redundantAutomation_2018}.
We identify a different failure mechanism that does not depend on social loafing or interpersonal anchoring: Shared error can arise when reviewers base separate assessments on the same AI-structured evidence. Three aspects of our results clarify this coupling.

First, reviewers worked separately while assessing the same probe, candidates, ranks, and similarity scores. The permutation benchmark found no clear excess agreement beyond what the reviewers' observed choices for the same case and condition would predict. From a distributed-cognition perspective, the ranked list and comparison interface are part of the system through which reviewers reach their judgments~\citep{hutchinsCognitionWild1995}. Agreement thus reflects two assessments of shared evidence.

Second, most \FalseConfirmations{} involved a candidate ranked first or second. This concentration of errors among higher-ranked candidates is consistent with automation bias if reviewers gave the system's prioritization undue weight. Higher-ranked distractors may also have looked more similar to the probe. Rank and score were strongly correlated, and both were held constant across conditions, so the contribution of the displayed cues remains open.

Third, evidential coupling matters when interpreting reviewers' confidence. In some \FalseConfirmations{}, both reviewers were highly confident in their choice of the same wrong candidate.

Taken together, these findings show why the reviewers were \emph{independent but not uncoupled}.
They worked separately, yet the same AI-ranked candidate list and comparison interface structured both judgments.
Future evaluations should test whether giving reviewers access to partially independent evidence reduces shared \FalseConfirmations{}.

\subsection{Two-Person Confirmation Blocked Many Errors but Did Not Resolve Cases}

When the confirmation rule withholds confirmation, the case still needs a path to resolution.
A \NoConsensus{} outcome should suspend candidate-based action and trigger a documented follow-up.
In our study, exact agreement determined which independently recorded selections could progress.
Resolving disagreement requires a further step. Article~14(5) of the \EUAIAct{} leaves open how reviewers should handle disagreement \citep{enqvistHumanOversightEU2023,EU_AI_Act_2024}.

One option is a structured discussion after both reviewers have recorded their assessments independently. Reviewers could compare observations, explain why they disagreed, and identify what additional evidence they need. The procedure should retain both initial judgments and document the reasons for any revisions. Revealing another reviewer's conclusions can introduce confirmation bias, so the procedure should preserve independent verification~\citep{ENFSI_Guideline_FRT_2022}.

Effective implementation requires explicit next steps for confirmed candidates, \JointListRejection{}, and \NoConsensus{}.
A predefined resolution path for disagreement should specify who reviews the case next and what additional evidence they can consider. Research on judgment aggregation shows that combining complementary expertise or errors can improve decision quality \citep{phillips_2018_face_recognition_accuracy,phillips_2025_partnership,hemmerComplementarityHumanAICollaboration2025}.
A third reviewer seeing the same ranked list may correct an idiosyncratic mistake, or may reproduce an error induced by shared AI evidence.
Alternatives such as specialist review, improved material, or independently configured retrieval therefore require evaluation.
Our study establishes the need for resolution, but leaves comparing these strategies to future work.

\subsection{Implications for Operational Practice and Policy Implementation}

When investigators use facial recognition on images from public spaces, the review procedure shapes which ranked candidates become investigative leads. The time and effort required to reach that decision depend on the mix of cases and how investigators resolve disagreements. Evaluations with trained reviewers should measure both search time and time spent resolving disagreements and test whether the observed decision patterns persist in practice.

Practitioners and regulators should specify whether safeguards such as mandatory inspection and two-person confirmation are intended to improve judgment, contain potentially unsafe outputs, or resolve disagreement.
Requiring two-person agreement before investigators act on a candidate can serve a meaningful purpose as \emph{oversight as friction} \citep{crootofHumansLoop2023}.
However, implementation guidance should be explicit about the exact purpose of oversight, what agreement authorizes, who can suspend action, and who resolves disagreement~\citep{sterzQuestEffectivenessHuman2024}.

Additionally, monitoring should reflect the purpose of each safeguard. Lead preservation and \ListRejection{} describe individual decisions. Rates of \FalseConfirmation{} and blocked valid leads show what the confirmation rule lets through and holds back. Disagreement rates, resolution time, and workload capture the demands of follow-up.
Similarity scores provide system-specific ranking signals.
Any additional uncertainty cue should be validated together with the inspection or escalation action it triggers.

These implications return to the operational scenario with which we opened this paper.
Formal safeguards become protective only when the interactive procedure specifies what reviewers can contest, what agreement authorizes, and how unresolved cases proceed.
As we have learned from the practitioners, digital facial recognition technologies increase efficiency in law enforcement operations. We warn, however, that a technology that supports life-altering decisions (and could be misused for mass surveillance without robust legal and procedural safeguards) needs to be subjected to the highest standards of effectiveness and proportionality as well.
While our study cannot answer questions of legality and proportionality, we contribute novel empirical insights for public debates on pressing questions: Despite technical feasibility, how high should legal and procedural barriers be to apply facial recognition technology in public spaces? How do we ensure these barriers are robustly applied? Who defines what a false positive is? How many false positives are acceptable? And how are false positives handled to mitigate harms?
\section{Limitations}
\label{sec:limitations}

Our behavioral findings come from a predominantly non-specialist sample that completed a standardized tutorial. Because analytical inclusion required passing the tutorial and attention check, the sample further represents participants who could successfully complete the structured onboarding and follow the task instructions. This design isolates how people without specialist routines responded to the same interfaces and cases, but it does not represent trained police or forensic examiners. The tutorial could not reproduce institutional training, repeated casework, legal authority, personal accountability, or access to the wider investigative context. We therefore do not interpret the observed effect sizes as estimates of operational performance. Studies with operational users in their working environment are needed to test which patterns persist under those conditions.

We reconstructed the workflow rather than observing the complete procedure inside a law-enforcement organization. Public guidance, legal analysis, and the artifact-level focus group with five practitioners support the plausibility of the reconstructed stages, technical sequence, candidate output, and assessment task. They do not validate end-to-end operations. Authorization, database choice, case preparation, downstream corroboration, and the consequences of delay or error remained outside the experiment. The study therefore evaluates a controlled interaction rather than operational effectiveness or legal compliance. The legal reconstruction and practitioner validation are situated in Germany, so transfer to other legal and organizational contexts remains to be tested.

The three equally frequent case types and 27 pipeline-derived top-five lists form a controlled testbed for case-conditional comparisons, not a prevalence-weighted estimate of operational errors or workload.
Filtering and manual curation favored technically valid, visually interpretable comparisons. The 27 selected lists cover a limited range of image conditions and do not establish how the observed patterns extend to other levels of image quality, pose, or occlusion.
Further, the eyes, nose, and mouth patches standardize comparison opportunities but do not constitute a complete forensic morphological examination. Because \OptionalFocusedInspection{} use was self-selected, its associations with behavior do not identify causal effects of inspection.

Finally, pair outcomes were reconstructed from independently completed tasks. This isolates \ExactTwoPersonConfirmation{} from interaction between reviewers, but does not represent a live procedure with sequential assessment, specialist escalation, arbitration, documentation duties, or shared organizational accountability. With 50 pairs per condition, rare events and observed zeros remain uncertain, especially for \ClearCase{} pair errors. Future studies should evaluate complete conflict-resolution procedures and measure both the safety of withheld outputs and the quality, cost, and timeliness of their eventual resolution.

\section{Conclusion}
\label{sec:conclusion}

We studied how people assess AI-ranked facial-recognition candidate lists and found that legally required human oversight is practically affected by interaction design in three ways: 

First, we found path dependence: candidates that reviewers incorrectly marked implausible in one interaction step were rarely recovered later.
Second, UI features can shift decisions unexpectedly. Supporting focused inspection did not generally improve oversight, as it resulted in more rejections, even when the target was indeed among the inspected candidates.
Finally, we found that two reviewers on the same case remained \emph{independent but not uncoupled}: they worked separately but assessed the same AI-ranked candidate list through the same interface.

Our work shows how current legal requirements become subject to interaction design when realizing the tools required for people to enact oversight in practice. Thus, we call for such safeguard procedures to be evaluated (also) by how the designed UI and thus workflow concretely improve judgment, reduce false confirmations, or provide a path for resolving disagreement. Our work highlights that these UI-dependent operational effects determine whether formal requirements of human oversight meaningfully protect fundamental rights or merely add friction.

\begin{acks}
We thank the \PractitionerAgency*{} and \CriminalLawScholar*{} for their time and feedback on the reconstructed workflow, its practical grounding, and its legal positioning. We also thank all study participants for their time. We thank the FIM Research Center for Information Management and the Fraunhofer-Institute for Applied Information Technology FIT for their support. This work received funding from the Volkswagen Foundation through the project ``FAIRLEA - Fair AI Research for Law Enforcement Agencies'' (9E156).
\end{acks}
\section*{Ethics and Privacy Statement}

The experiment used fixed research stimuli derived from a research subset of \VGGFaceTwo{} \citep{VGGFace2} and produced no operational identification or investigative action. No participant-level data or experimental records are released. We likewise do not redistribute the source images, identity labels, derived face embeddings or templates, case manifests, or reconstructed reference database.

The released study interface contains only the same two illustrative cases used in the paper's interface figures. Their faces were AI-generated using Google Gemini 3.1 Pro\footnote{\url{https://deepmind.google/models/gemini/pro/}}. These cases were not shown to participants and were not included in our analyses.

\bibliographystyle{ACM-Reference-Format}
\bibliography{bibliographies/references}

\appendix
\section{Supplementary Study Details}
\label{app:study-details}
\label{app:participant-pool}

We defined inclusion criteria before the final analytical exports.
Participants had to pass the tutorial, spend at least five minutes in it, pass the attention check, complete all required decisions, and average at least one minute per regular case.
The case-time threshold yielded zero additional exclusions.
The system released slots for reuse when participants failed an inclusion criterion.
Pair analyses required both independently assigned members of a pair to provide valid records.

Across the three \Prolific{} studies, 497 unique study sessions were initiated: 171 in \OverviewOnly{}, 168 in \OptionalFocusedInspection{}, and 158 in \RequiredFocusedInspection{}. Of these, 65 ended before tutorial completion, 104 completed the tutorial but failed its check, eight passed the tutorial but did not yield a complete study record, and 20 completed the study but failed the attention check.
All 20 participants excluded for failing the main-study attention check were compensated.

\begin{figure*}[t]
  \centering
  \includegraphics[width=0.8\linewidth]{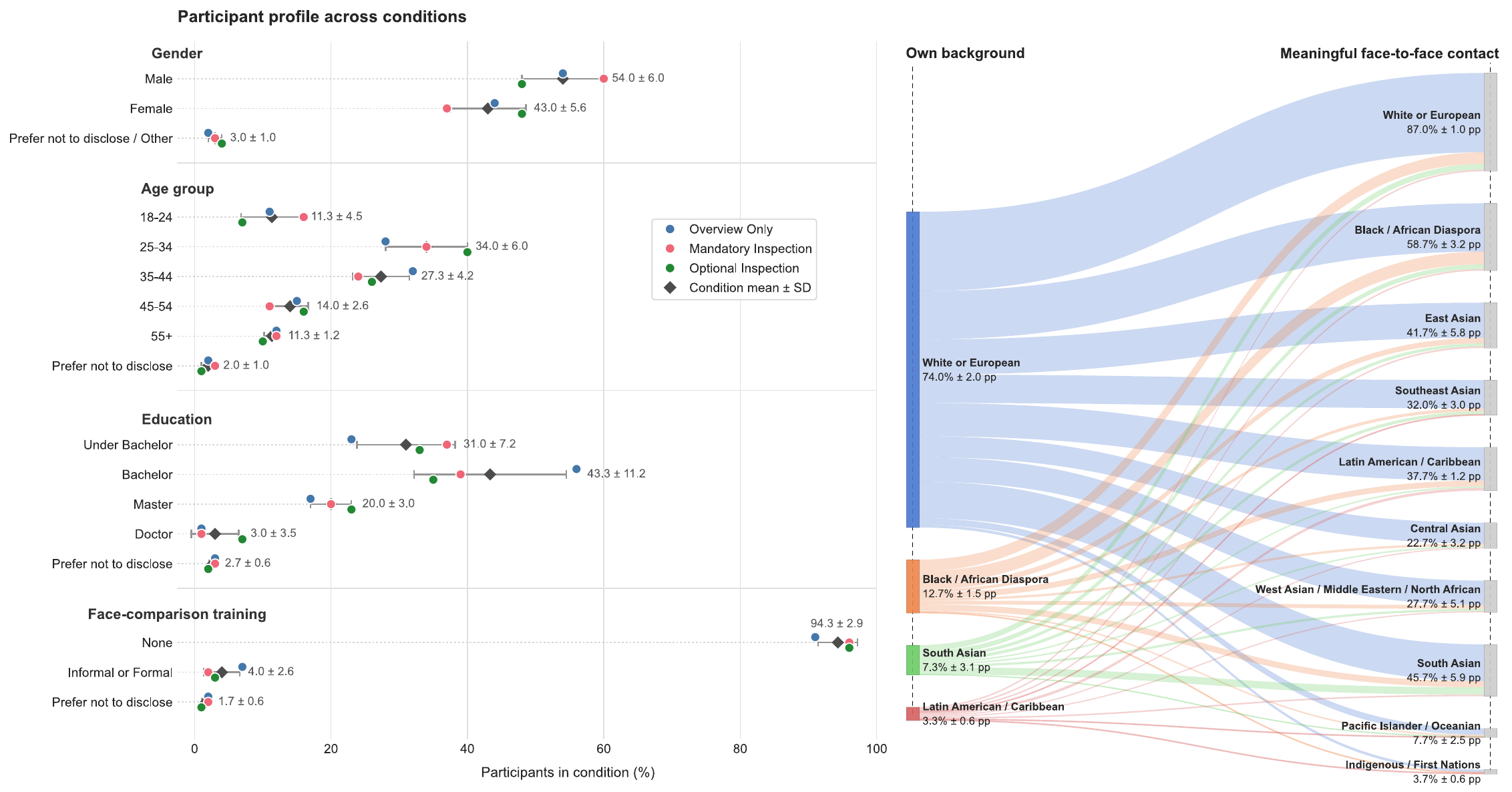}
  \caption{Characterization of the final analytical sample. The left panel compares gender, age group, education, and previous face-comparison training across the three interface cohorts ($n=100$ per condition). The right panel relates self-reported ethnic or cultural background to meaningful face-to-face contact. These are descriptive, multiple-response measures and are not included as experimental factors.}
  \Description{A participant-profile figure combines a dot plot on the left with an alluvial diagram on the right. The dot plot uses blue, pink, and green circles for the Overview Only, Mandatory Inspection, and Optional Inspection cohorts and a black diamond with an interval for the across-condition mean and standard deviation. Mean percentages are 54.0 male, 43.0 female, and 3.0 other or undisclosed. The largest age groups are 25--34 at 34.0 percent and 35--44 at 27.3 percent. Education is 31.0 percent below bachelor level, 43.3 percent bachelor, 20.0 percent master, 3.0 percent doctorate, and 2.7 percent undisclosed. A mean of 94.3 percent reports no face-comparison training, 4.0 percent reports informal or formal training, and 1.7 percent does not disclose. The alluvial diagram links multiple-response self-reported backgrounds on the left to groups with whom participants report meaningful face-to-face contact on the right. The largest own-background categories are White or European at 74.0 percent, Black or African Diaspora at 12.7 percent, South Asian at 7.3 percent, and Latin American or Caribbean at 3.3 percent. Reported contact is broader: 87.0 percent White or European, 58.7 percent Black or African Diaspora, 45.7 percent South Asian, 41.7 percent East Asian, 37.7 percent Latin American or Caribbean, 32.0 percent Southeast Asian, 27.7 percent West Asian, Middle Eastern, or North African, 22.7 percent Central Asian, 7.7 percent Pacific Islander or Oceanian, and 3.7 percent Indigenous or First Nations.}
  \label{fig:sample-characteristics}
\end{figure*}

Among included participants, median recorded completion times were $17.1$ minutes for \OverviewOnly{} (IQR $13.2$--$23.6$), $24.0$ minutes for \OptionalFocusedInspection{} (IQR $18.8$--$31.6$), and $25.9$ minutes for \RequiredFocusedInspection{} (IQR $19.7$--$33.5$).
Figure~\ref{fig:sample-characteristics} summarizes the participant characteristics by condition.

\section{Technical Reproducibility Details}
\label{app:technical-details}

Before data collection, we exported all participant-facing images, ranks, scores, and ground-truth relations to versioned manifests.

Images qualified for the reference-database pool if they contained exactly one detected face with confidence $s\geq0.98$, all five landmarks were consistent with the detected box within a four-pixel tolerance, and alignment succeeded.
We retained identities with at least two valid images and used a fixed-seed shuffle to create disjoint enrollment and probe partitions containing at least one image each.
A greedy quality-diversity procedure selected enrollment images. Their detection-confidence- and sharpness-weighted normalized mean formed the identity template \citep{sharpness_proxy,face-template,corseset}.
The sharpness proxy was the variance of the Laplacian of aligned grayscale face crops. These values were transformed using $\log(1+\nu)$, where $\nu$ denotes the Laplacian variance, and normalized within each identity before being multiplied by detection confidence to obtain the image weights.
Cosine similarity first retrieved the five highest-ranked identities, after which image-level comparison selected one candidate image and score for each identity.

We selected cases from the top-five outputs using the presence and retrieval rank $r_{\mathrm{true}}$ of the probe's true identity, the leading score $s_1$, and the top-two separation $\Delta_{1,2}=s_1-s_2$. \ClearCase{} cases required $r_{\mathrm{true}}=1$ and prioritized large values of $s_1$ and $\Delta_{1,2}$. \AmbiguousCase{} cases required $r_{\mathrm{true}}\leq5$ and prioritized small score separations. For \AbsentFiveCase{} cases, the true identity was enrolled in the reference database but absent from the returned top five.

During manual curation, cases were inspected for face detection, alignment quality, landmark placement, candidate plausibility, and the suitability of the facial regions used by the interface.
Where necessary, landmarks were corrected and the aligned crops, embeddings, similarity scores, and facial regions were recomputed.
Manifest validation confirmed the intended ground-truth relation and score order, five distinct candidate identities per list, non-repeating identities within each set, and all metadata required by the interface. Section~\ref{sec:testbed} reports aggregate score separations.

\begin{table*}[t]
  \caption{Components of the reimplemented candidate-list pipeline.}
  \Description{A four-column table summarizes five stages of the reimplemented candidate-list pipeline. The columns name the processing stage, the implemented component, its training or source data, and the artifact retained for case construction. Detection uses RetinaFace with a ResNet-50 backbone and retains a face box, confidence, and five landmarks. Alignment applies the canonical ArcFace geometry and retains a 112-by-112 face crop. Representation uses ArcFace with an IResNet-50 backbone trained on MS1MV3 and retains a normalized 512-dimensional embedding. Reference-database construction aggregates selected VGGFace2 image embeddings into one template per identity. Retrieval performs two-stage cosine-similarity search and retains the five highest-ranked identities with one selected image and image-level score per identity.}
  \label{tab:technical-components}
  \centering
  \small
  \begin{tabular}{@{}p{0.12\textwidth}p{0.29\textwidth}p{0.19\textwidth}p{0.29\textwidth}@{}}
    \toprule
    Stage & Implemented component & Training/source data & Retained artifact \\
    \midrule
    Detection & \RetinaFace{} with \ResNetFifty{}, feature-pyramid, and SSH-style deformable context modules \citep{RetinaFace,ResNet,FPN_1,SSH,DCN_1,DCN_2} & \WIDERFACE{} \citep{WiderFace-Dataset} & Face box, confidence, and five landmarks \\
    Alignment & Similarity transform to the canonical ArcFace geometry & Detector landmarks & Aligned $112\times112$ face crop \\
    Representation & \ArcFace{} with an \IResNetFifty{} backbone \citep{ArcFace,IResNet-50} & \MSOneMVThree{} \citep{ms1mv3-dataset} & L2-normalized 512-dimensional embedding \\
    Reference database & Quality-diversity template aggregation and retained image embeddings \citep{face-template,sharpness_proxy,corseset} & \VGGFaceTwo{} \citep{VGGFace2} & One template and selected image embeddings per identity \\
    Retrieval & Two-stage cosine-similarity search \citep{DeepFace-EMD,Re-Ranking} & Frozen reference-database and probe split & Five highest-ranked identities, one selected image and image-level score per identity \\
    \bottomrule
  \end{tabular}
\end{table*}
\section{Statistical Reference}
\label{app:statistical-reference}
We analyzed binary outcomes with binomial-logit mixed-effects models. Random intercepts were included for participant and case in individual participant--case models, participant and case--candidate in candidate-level \ScreeningStage{} and optional-use models, case--candidate in candidate-selection alignment models, and pair and case in pair-outcome models as applicable.
Optional-use models used data from \OptionalFocusedInspection{} only.
We modeled rank and score separately because they were strongly correlated.
We used Gaussian mixed-effects models for confidence on its original $0$--$100$ scale and for log-transformed \ScreeningStage{} time (in seconds).
Exact-$100$ confidence responses used a binomial-logit model. We obtained marginal probabilities and response-scale contrasts with \texttt{emmeans}.
All 33 models converged with non-singular~fits.

Probability contrasts are marginal response-scale differences in percentage points ($\Delta$pp). OR and ROR denote odds ratios and ratios of odds ratios, respectively. Time effects are ratios of geometric means. Model-adjusted estimates account for the fitted model structure. All $95\%$ confidence intervals are pointwise and unadjusted.

The tables~\ref{tab:statistical-reference-baseline}--\ref{tab:statistical-reference-confidence} report two-sided unadjusted $p$-values and, where applicable, Holm-adjusted $p$-values as a sensitivity analysis. Each Holm-family identifier marks a complete set of tests adjusted jointly. Families are defined by outcome and analytical question within each case type. Multi-test families contain three interface or coverage contrasts, condition-specific slope tests, or condition-specific gap tests. Rank and score analyses form separate families, as do slope tests and between-condition slope contrasts. Dashes in the Holm columns mark single-contrast analyses. Baseline rows report marginal estimates without $p$-values.

For the conditional permutation benchmark, Reviewer B outcomes were permuted within each condition and individual case, preserving reviewer-specific choice distributions ($10{,}000$ permutations). None of the $36$ two-sided, unadjusted tests yielded $p<.05$ (minimum $p=.067$).

\begin{table*}[t]
  \centering
  \scriptsize
  \caption{Unified statistical reference, Part I: Model-adjusted \OverviewOnly{} baseline estimands. Single-reviewer and pair outcomes were estimated in separate binary models and therefore need not sum to $100\%$.}
  \Description{A six-column table reports Overview Only baseline estimands. Columns identify the model family, outcome, case type, estimand, estimate with 95-percent confidence interval, and p-value. Rows first report single- and shared-lead availability for Clear and Ambiguous cases. They then report review correctness for individual reviewers, wrong candidate selections, and list rejections across applicable case types. The final rows report pair-level correct confirmation, false confirmation, joint list rejection, and no consensus. All entries are marginal probabilities. Baseline rows have no p-values, and a Clear joint-list-rejection entry is marked as a structural zero.}
  \label{tab:statistical-reference-baseline}
  {\setlength{\tabcolsep}{3pt}\renewcommand{\arraystretch}{0.94}
  \begin{tabular}{@{}p{0.08\textwidth}p{0.20\textwidth}p{0.08\textwidth}p{0.20\textwidth}p{0.20\textwidth}p{0.07\textwidth}@{}}
    \toprule
    Family & Outcome & Case type & Estimand or contrast & Estimate [95\% CI] & $p$ \\
    \midrule
    Baseline & Single true lead available & Clear & Overview marginal probability & $99.5\%$ [$98.8$, $100.0$] & --- \\
    Baseline & Single true lead available & Ambiguous & Overview marginal probability & $29.4\%$ [$16.2$, $42.7$] & --- \\
    Baseline & Shared true lead available & Clear & Overview marginal probability & $99.3\%$ [$98.1$, $100.0$] & --- \\
    Baseline & Shared true lead available & Ambiguous & Overview marginal probability & $8.5\%$ [$0.0$, $17.6$] & --- \\
    \addlinespace[0.3em]
    Baseline & \ReviewCorrectness{} & Clear & Overview marginal probability & $97.3\%$ [$95.3$, $99.3$] & --- \\
    Baseline & \ReviewCorrectness{} & Ambiguous & Overview marginal probability & $16.4\%$ [$8.7$, $24.0$] & --- \\
    Baseline & \ReviewCorrectness{} & Absent@5 & Overview marginal probability & $13.6\%$ [$7.0$, $20.1$] & --- \\
    Baseline & Wrong candidate selection & Clear & Overview marginal probability & $1.5\%$ [$0.2$, $2.7$] & --- \\
    Baseline & Wrong candidate selection & Ambiguous & Overview marginal probability & $65.9\%$ [$54.3$, $77.5$] & --- \\
    Baseline & \ListRejectionCap{} & Clear & Overview marginal probability & $0.2\%$ [$0.0$, $0.5$] & --- \\
    Baseline & \ListRejectionCap{} & Ambiguous & Overview marginal probability & $8.7\%$ [$3.6$, $13.9$] & --- \\
    \addlinespace[0.3em]
    Baseline & \CorrectConfirmationCap{} & Clear & Overview marginal probability & $96.0\%$ [$92.2$, $99.8$] & --- \\
    Baseline & \CorrectConfirmationCap{} & Ambiguous & Overview marginal probability & $3.7\%$ [$0.0$, $7.4$] & --- \\
    Baseline & \FalseConfirmationCap{} & Ambiguous & Overview marginal probability & $18.0\%$ [$9.4$, $26.6$] & --- \\
    Baseline & \FalseConfirmationCap{} & Absent@5 & Overview marginal probability & $19.5\%$ [$10.5$, $28.4$] & --- \\
    Baseline & \JointListRejectionCap{} & Clear & Overview marginal probability & $0.0\%$ (structural zero) & --- \\
    Baseline & \JointListRejectionCap{} & Ambiguous & Overview marginal probability & $0.4\%$ [$0.0$, $1.7$] & --- \\
    Baseline & \JointListRejectionCap{} & Absent@5 & Overview marginal probability & $0.2\%$ [$0.0$, $0.8$] & --- \\
    Baseline & \NoConsensusCap{} & Clear & Overview marginal probability & $6.5\%$ [$2.6$, $10.5$] & --- \\
    Baseline & \NoConsensusCap{} & Ambiguous & Overview marginal probability & $68.2\%$ [$60.6$, $75.8$] & --- \\
    Baseline & \NoConsensusCap{} & Absent@5 & Overview marginal probability & $76.9\%$ [$70.0$, $83.8$] & --- \\
    \bottomrule
  \end{tabular}}
\end{table*}

\begin{table*}[t]
  \centering
  \scriptsize
  \caption{Unified statistical reference, Part II: Individual condition contrasts.}
  \Description{An eight-column table reports Individual condition contrasts. Columns identify analysis, outcome, case type, Holm-family identifier, estimand or contrast, estimate with a pointwise 95-percent confidence interval, unadjusted p-value, and Holm-adjusted p-value. All three interface contrasts are reported for lead preservation in Clear and Ambiguous cases, distractor retention in Ambiguous and Absent@5 cases, and review correctness in all three case types.}
  \label{tab:statistical-reference-individual}
  {\setlength{\tabcolsep}{2.5pt}\renewcommand{\arraystretch}{0.94}
  \begin{tabular}{@{}p{0.075\textwidth}p{0.15\textwidth}p{0.075\textwidth}p{0.075\textwidth}p{0.19\textwidth}p{0.195\textwidth}p{0.08\textwidth}p{0.06\textwidth}@{}}
    \toprule
    Analysis & Outcome & Case type & Holm family & Estimand or contrast & Estimate [95\% CI] & $p^{\text{unadjusted}}$ & $p^{\text{Holm}}$ \\
    \midrule
    Individual & Lead preservation & Clear & F1 & Optional $-$ Overview & $0.0$ pp [$-0.9$, $+0.9$] & $.999$ & $1.000$ \\
    Individual & Lead preservation & Clear & F1 & Mandatory $-$ Overview & $-0.2$ pp [$-1.3$, $+0.8$] & $.658$ & $1.000$ \\
    Individual & Lead preservation & Clear & F1 & Mandatory $-$ Optional & $-0.2$ pp [$-1.3$, $+0.8$] & $.657$ & $1.000$ \\
    Individual & Lead preservation & Ambiguous & F2 & Optional $-$ Overview & $-4.3$ pp [$-11.9$, $+3.2$] & $.262$ & $.351$ \\
    Individual & Lead preservation & Ambiguous & F2 & Mandatory $-$ Overview & $-9.2$ pp [$-16.9$, $-1.6$] & $.018$ & $.055$ \\
    Individual & Lead preservation & Ambiguous & F2 & Mandatory $-$ Optional & $-4.9$ pp [$-12.0$, $+2.2$] & $.176$ & $.351$ \\
    \addlinespace[0.3em]
    Individual & Distractor retention & Ambiguous & F3 & Optional $-$ Overview & $-6.0$ pp [$-10.9$, $-1.0$] & $.018$ & $.053$ \\
    Individual & Distractor retention & Ambiguous & F3 & Mandatory $-$ Overview & $-4.0$ pp [$-9.0$, $+1.0$] & $.120$ & $.240$ \\
    Individual & Distractor retention & Ambiguous & F3 & Mandatory $-$ Optional & $+2.0$ pp [$-2.4$, $+6.5$] & $.372$ & $.372$ \\
    Individual & Distractor retention & Absent@5 & F4 & Optional $-$ Overview & $-6.5$ pp [$-11.3$, $-1.6$] & $.009$ & $.026$ \\
    Individual & Distractor retention & Absent@5 & F4 & Mandatory $-$ Overview & $-5.6$ pp [$-10.4$, $-0.8$] & $.023$ & $.046$ \\
    Individual & Distractor retention & Absent@5 & F4 & Mandatory $-$ Optional & $+0.9$ pp [$-3.3$, $+5.0$] & $.689$ & $.689$ \\
    \addlinespace[0.3em]
    Individual & \ReviewCorrectness{} & Clear & F5 & Optional $-$ Overview & $0.0$ pp [$-2.3$, $+2.3$] & $.996$ & $.996$ \\
    Individual & \ReviewCorrectness{} & Clear & F5 & Mandatory $-$ Overview & $-4.3$ pp [$-7.9$, $-0.7$] & $.020$ & $.061$ \\
    Individual & \ReviewCorrectness{} & Clear & F5 & Mandatory $-$ Optional & $-4.3$ pp [$-7.8$, $-0.7$] & $.020$ & $.061$ \\
    Individual & \ReviewCorrectness{} & Ambiguous & F6 & Optional $-$ Overview & $-4.1$ pp [$-9.9$, $+1.7$] & $.166$ & $.261$ \\
    Individual & \ReviewCorrectness{} & Ambiguous & F6 & Mandatory $-$ Overview & $-7.8$ pp [$-13.7$, $-2.0$] & $.009$ & $.026$ \\
    Individual & \ReviewCorrectness{} & Ambiguous & F6 & Mandatory $-$ Optional & $-3.7$ pp [$-8.6$, $+1.1$] & $.130$ & $.261$ \\
    Individual & \ReviewCorrectness{} & Absent@5 & F7 & Optional $-$ Overview & $+11.2$ pp [$+4.1$, $+18.4$] & $.002$ & $.007$ \\
    Individual & \ReviewCorrectness{} & Absent@5 & F7 & Mandatory $-$ Overview & $+8.1$ pp [$+1.5$, $+14.8$] & $.017$ & $.033$ \\
    Individual & \ReviewCorrectness{} & Absent@5 & F7 & Mandatory $-$ Optional & $-3.1$ pp [$-10.3$, $+4.1$] & $.399$ & $.399$ \\
    \bottomrule
  \end{tabular}}
\end{table*}

\begin{table*}[t]
  \centering
  \scriptsize
  \caption{Unified statistical reference, Part III: Optional-use associations, pair-level contrasts, and all-candidate screening slopes. Optional patch use and coverage were self-selected. ORs are per one-position rank improvement or one-SD score increase.}
  \Description{An eight-column table contains three analysis blocks: optional-use associations, pair-level condition contrasts, and all-candidate screening slopes. Columns identify analysis, outcome, case type, Holm-family identifier, estimand or contrast, estimate with a pointwise 95-percent confidence interval, unadjusted p-value, and Holm-adjusted p-value. The optional-use block reports Rank 5 versus Rank 1 patch uptake, patched versus unpatched candidate retention, and all three comparisons among no, partial, and full coverage for review correctness and screening time. Optional patch use and coverage were self-selected, so these results are associational. The pair-level block reports all three interface comparisons for shared distractor retention in Ambiguous and Absent@5 cases, correct confirmation in Clear and Ambiguous cases, false confirmation in Ambiguous and Absent@5 cases, and no consensus in all three case types. The alignment block reports 18 screening slopes for AI rank and score across all three conditions and case types. Probability contrasts are differences in percentage points. Time comparisons are ratios of geometric means. Screening slopes are odds ratios per one-position rank improvement or one-SD score increase.}
  \label{tab:statistical-reference-optional}
  {\setlength{\tabcolsep}{2.5pt}\renewcommand{\arraystretch}{0.94}
  \begin{tabular}{@{}p{0.075\textwidth}p{0.15\textwidth}p{0.075\textwidth}p{0.075\textwidth}p{0.19\textwidth}p{0.195\textwidth}p{0.08\textwidth}p{0.06\textwidth}@{}}
    \toprule
    Analysis & Outcome & Case type & Holm family & Estimand or contrast & Estimate [95\% CI] & $p^{\text{unadjusted}}$ & $p^{\text{Holm}}$ \\
    \midrule
    Optional & Patch uptake & Clear & --- & Rank 5 $-$ Rank 1 & $-25.0$ pp [$-37.8$, $-12.3$] & $<.001$ & --- \\
    Optional & Patch uptake & Ambiguous & --- & Rank 5 $-$ Rank 1 & $-24.2$ pp [$-36.5$, $-11.8$] & $<.001$ & --- \\
    Optional & Patch uptake & Absent@5 & --- & Rank 5 $-$ Rank 1 & $-24.1$ pp [$-36.5$, $-11.7$] & $<.001$ & --- \\
    \addlinespace[0.3em]
    Optional & Distractor retention & Clear & --- & Patched $-$ unpatched & $+4.4$ pp [$+1.7$, $+7.0$] & $.001$ & --- \\
    Optional & Distractor retention & Ambiguous & --- & Patched $-$ unpatched & $+12.1$ pp [$+6.4$, $+17.8$] & $<.001$ & --- \\
    Optional & Distractor retention & Absent@5 & --- & Patched $-$ unpatched & $+9.2$ pp [$+4.3$, $+14.0$] & $<.001$ & --- \\
    \addlinespace[0.3em]
    Optional & Lead preservation & Ambiguous & --- & Patched $-$ unpatched & $+8.2$ pp [$-2.6$, $+18.9$] & $.136$ & --- \\
    \addlinespace[0.3em]
    Optional & \ReviewCorrectness{} & Clear & F8 & Partial $-$ no coverage & $-0.4$ pp [$-3.1$, $+2.3$] & $.755$ & $.755$ \\
    Optional & \ReviewCorrectness{} & Clear & F8 & Full $-$ no coverage & $-3.7$ pp [$-8.5$, $+1.2$] & $.136$ & $.408$ \\
    Optional & \ReviewCorrectness{} & Clear & F8 & Full $-$ partial coverage & $-3.2$ pp [$-8.2$, $+1.7$] & $.198$ & $.408$ \\
    Optional & \ReviewCorrectness{} & Ambiguous & F9 & Partial $-$ no coverage & $-0.9$ pp [$-11.4$, $+9.6$] & $.872$ & $.872$ \\
    Optional & \ReviewCorrectness{} & Ambiguous & F9 & Full $-$ no coverage & $-6.1$ pp [$-15.3$, $+3.2$] & $.200$ & $.601$ \\
    Optional & \ReviewCorrectness{} & Ambiguous & F9 & Full $-$ partial coverage & $-5.2$ pp [$-14.0$, $+3.6$] & $.249$ & $.601$ \\
    Optional & \ReviewCorrectness{} & Absent@5 & F10 & Partial $-$ no coverage & $-3.3$ pp [$-16.7$, $+10.1$] & $.627$ & $1.000$ \\
    Optional & \ReviewCorrectness{} & Absent@5 & F10 & Full $-$ no coverage & $-3.2$ pp [$-16.3$, $+9.8$] & $.625$ & $1.000$ \\
    Optional & \ReviewCorrectness{} & Absent@5 & F10 & Full $-$ partial coverage & $+0.1$ pp [$-11.7$, $+11.9$] & $.990$ & $1.000$ \\
    \addlinespace[0.3em]
    Optional & \ScreeningStage{} time & Clear & F11 & Partial $/$ no coverage & $\times2.36$ [$2.07$, $2.70$] & $<.001$ & $<.001$ \\
    Optional & \ScreeningStage{} time & Clear & F11 & Full $/$ no coverage & $\times3.08$ [$2.66$, $3.56$] & $<.001$ & $<.001$ \\
    Optional & \ScreeningStage{} time & Clear & F11 & Full $/$ partial coverage & $\times1.30$ [$1.13$, $1.50$] & $<.001$ & $<.001$ \\
    Optional & \ScreeningStage{} time & Ambiguous & F12 & Partial $/$ no coverage & $\times2.11$ [$1.83$, $2.44$] & $<.001$ & $<.001$ \\
    Optional & \ScreeningStage{} time & Ambiguous & F12 & Full $/$ no coverage & $\times2.41$ [$2.09$, $2.79$] & $<.001$ & $<.001$ \\
    Optional & \ScreeningStage{} time & Ambiguous & F12 & Full $/$ partial coverage & $\times1.14$ [$1.00$, $1.31$] & $.050$ & $.050$ \\
    Optional & \ScreeningStage{} time & Absent@5 & F13 & Partial $/$ no coverage & $\times1.74$ [$1.50$, $2.01$] & $<.001$ & $<.001$ \\
    Optional & \ScreeningStage{} time & Absent@5 & F13 & Full $/$ no coverage & $\times2.30$ [$1.98$, $2.67$] & $<.001$ & $<.001$ \\
    Optional & \ScreeningStage{} time & Absent@5 & F13 & Full $/$ partial coverage & $\times1.32$ [$1.16$, $1.51$] & $<.001$ & $<.001$ \\
    \addlinespace
    \midrule
    \addlinespace
    Pair & Shared distractor retention & Ambiguous & F14 & Optional $-$ Overview & $-15.5$ pp [$-28.9$, $-2.1$] & $.023$ & $.069$ \\
    Pair & Shared distractor retention & Ambiguous & F14 & Mandatory $-$ Overview & $-0.7$ pp [$-15.3$, $+13.9$] & $.927$ & $.927$ \\
    Pair & Shared distractor retention & Ambiguous & F14 & Mandatory $-$ Optional & $+14.8$ pp [$+1.4$, $+28.3$] & $.030$ & $.069$ \\
    Pair & Shared distractor retention & Absent@5 & F15 & Optional $-$ Overview & $-17.9$ pp [$-31.9$, $-3.9$] & $.012$ & $.037$ \\
    Pair & Shared distractor retention & Absent@5 & F15 & Mandatory $-$ Overview & $-17.1$ pp [$-31.2$, $-3.1$] & $.017$ & $.037$ \\
    Pair & Shared distractor retention & Absent@5 & F15 & Mandatory $-$ Optional & $+0.8$ pp [$-11.9$, $+13.4$] & $.905$ & $.905$ \\
    \addlinespace[0.3em]
    Pair & \CorrectConfirmationCap{} & Clear & F16 & Optional $-$ Overview & $+0.3$ pp [$-3.7$, $+4.2$] & $.891$ & $.891$ \\
    Pair & \CorrectConfirmationCap{} & Clear & F16 & Mandatory $-$ Overview & $-7.1$ pp [$-14.4$, $+0.1$] & $.054$ & $.133$ \\
    Pair & \CorrectConfirmationCap{} & Clear & F16 & Mandatory $-$ Optional & $-7.4$ pp [$-14.6$, $-0.2$] & $.044$ & $.133$ \\
    Pair & \CorrectConfirmationCap{} & Ambiguous & F17 & Optional $-$ Overview & $-1.5$ pp [$-4.7$, $+1.8$] & $.376$ & $.616$ \\
    Pair & \CorrectConfirmationCap{} & Ambiguous & F17 & Mandatory $-$ Overview & $-2.7$ pp [$-6.0$, $+0.7$] & $.117$ & $.350$ \\
    Pair & \CorrectConfirmationCap{} & Ambiguous & F17 & Mandatory $-$ Optional & $-1.2$ pp [$-3.5$, $+1.1$] & $.308$ & $.616$ \\
    \addlinespace[0.3em]
    Pair & \FalseConfirmationCap{} & Ambiguous & F18 & Optional $-$ Overview & $-2.7$ pp [$-11.2$, $+5.9$] & $.540$ & $.540$ \\
    Pair & \FalseConfirmationCap{} & Ambiguous & F18 & Mandatory $-$ Overview & $+5.9$ pp [$-3.7$, $+15.6$] & $.228$ & $.457$ \\
    Pair & \FalseConfirmationCap{} & Ambiguous & F18 & Mandatory $-$ Optional & $+8.6$ pp [$-0.8$, $+18.1$] & $.074$ & $.223$ \\
    Pair & \FalseConfirmationCap{} & Absent@5 & F19 & Optional $-$ Overview & $-7.7$ pp [$-16.2$, $+0.8$] & $.076$ & $.229$ \\
    Pair & \FalseConfirmationCap{} & Absent@5 & F19 & Mandatory $-$ Overview & $-3.9$ pp [$-12.7$, $+4.9$] & $.391$ & $.673$ \\
    Pair & \FalseConfirmationCap{} & Absent@5 & F19 & Mandatory $-$ Optional & $+3.8$ pp [$-4.0$, $+11.6$] & $.337$ & $.673$ \\
    \addlinespace[0.3em]
    Pair & \NoConsensusCap{} & Clear & F20 & Optional $-$ Overview & $0.0$ pp [$-5.6$, $+5.6$] & $.999$ & $.999$ \\
    Pair & \NoConsensusCap{} & Clear & F20 & Mandatory $-$ Overview & $+9.2$ pp [$+2.2$, $+16.3$] & $.011$ & $.032$ \\
    Pair & \NoConsensusCap{} & Clear & F20 & Mandatory $-$ Optional & $+9.2$ pp [$+2.2$, $+16.3$] & $.011$ & $.032$ \\
    Pair & \NoConsensusCap{} & Ambiguous & F21 & Optional $-$ Overview & $+2.0$ pp [$-8.6$, $+12.7$] & $.710$ & $1.000$ \\
    Pair & \NoConsensusCap{} & Ambiguous & F21 & Mandatory $-$ Overview & $0.0$ pp [$-10.7$, $+10.7$] & $1.000$ & $1.000$ \\
    Pair & \NoConsensusCap{} & Ambiguous & F21 & Mandatory $-$ Optional & $-2.0$ pp [$-12.7$, $+8.6$] & $.710$ & $1.000$ \\
    Pair & \NoConsensusCap{} & Absent@5 & F22 & Optional $-$ Overview & $+2.7$ pp [$-6.8$, $+12.1$] & $.579$ & $1.000$ \\
    Pair & \NoConsensusCap{} & Absent@5 & F22 & Mandatory $-$ Overview & $0.0$ pp [$-9.7$, $+9.7$] & $1.000$ & $1.000$ \\
    Pair & \NoConsensusCap{} & Absent@5 & F22 & Mandatory $-$ Optional & $-2.7$ pp [$-12.1$, $+6.8$] & $.580$ & $1.000$ \\
    \addlinespace
    \midrule
    \addlinespace
    Alignment & Screening retention, rank & Clear & F23 & Overview slope & OR $5.62$ [$3.84$, $8.22$] & $<.001$ & $<.001$ \\
    Alignment & Screening retention, rank & Clear & F23 & Mandatory slope & OR $6.64$ [$4.49$, $9.81$] & $<.001$ & $<.001$ \\
    Alignment & Screening retention, rank & Clear & F23 & Optional slope & OR $6.02$ [$4.09$, $8.85$] & $<.001$ & $<.001$ \\
    Alignment & Screening retention, rank & Ambiguous & F24 & Overview slope & OR $1.41$ [$1.00$, $1.98$] & $.050$ & $.100$ \\
    Alignment & Screening retention, rank & Ambiguous & F24 & Mandatory slope & OR $1.47$ [$1.05$, $2.07$] & $.026$ & $.079$ \\
    Alignment & Screening retention, rank & Ambiguous & F24 & Optional slope & OR $1.35$ [$0.96$, $1.90$] & $.084$ & $.100$ \\
    Alignment & Screening retention, rank & Absent@5 & F25 & Overview slope & OR $1.54$ [$1.10$, $2.17$] & $.012$ & $.037$ \\
    Alignment & Screening retention, rank & Absent@5 & F25 & Mandatory slope & OR $1.41$ [$1.00$, $1.98$] & $.050$ & $.050$ \\
    Alignment & Screening retention, rank & Absent@5 & F25 & Optional slope & OR $1.49$ [$1.06$, $2.10$] & $.021$ & $.043$ \\
    \addlinespace[0.3em]
    Alignment & Screening retention, score & Clear & F26 & Overview slope & OR $9.06$ [$6.38$, $12.89$] & $<.001$ & $<.001$ \\
    Alignment & Screening retention, score & Clear & F26 & Mandatory slope & OR $9.69$ [$6.77$, $13.86$] & $<.001$ & $<.001$ \\
    Alignment & Screening retention, score & Clear & F26 & Optional slope & OR $9.95$ [$6.98$, $14.19$] & $<.001$ & $<.001$ \\
    Alignment & Screening retention, score & Ambiguous & F27 & Overview slope & OR $2.14$ [$1.28$, $3.58$] & $.004$ & $.008$ \\
    Alignment & Screening retention, score & Ambiguous & F27 & Mandatory slope & OR $2.64$ [$1.57$, $4.44$] & $<.001$ & $<.001$ \\
    Alignment & Screening retention, score & Ambiguous & F27 & Optional slope & OR $2.09$ [$1.24$, $3.51$] & $.006$ & $.008$ \\
    Alignment & Screening retention, score & Absent@5 & F28 & Overview slope & OR $2.32$ [$1.17$, $4.61$] & $.017$ & $.045$ \\
    Alignment & Screening retention, score & Absent@5 & F28 & Mandatory slope & OR $2.36$ [$1.18$, $4.71$] & $.015$ & $.045$ \\
    Alignment & Screening retention, score & Absent@5 & F28 & Optional slope & OR $2.08$ [$1.04$, $4.15$] & $.038$ & $.045$ \\
    \bottomrule
  \end{tabular}}
\end{table*}

\begin{table*}[t]
  \centering
  \scriptsize
  \caption{Unified statistical reference, Part IV: Candidate-selection slopes for all candidates, screening-score slope contrasts, and distractor-only rank associations. Rank effects denote a one-position improvement. Score effects denote a one-SD increase. All-candidate screening slopes are reported in Table~\ref{tab:statistical-reference-optional}. Both sets of all-candidate slopes are shown in Figure~\ref{fig:shared-ai-prioritization}.}
  \Description{An eight-column table reports candidate-selection alignment with AI rank and score and between-condition comparisons of screening score slopes. Columns identify analysis, outcome, case type, Holm-family identifier, estimand or contrast, estimate with a pointwise 95-percent confidence interval, unadjusted p-value, and Holm-adjusted p-value. Eighteen rows report candidate-selection slopes for rank and score using all candidates across all three conditions and case types. Six rows compare all-candidate screening score slopes between conditions in Ambiguous and Absent@5 cases. A separate distractor-only analysis reports six candidate-selection rank slopes and six between-condition comparisons for those two case types. Slope estimates are odds ratios. Between-condition comparisons are ratios of odds ratios.}
  \label{tab:statistical-reference-alignment}
  {\setlength{\tabcolsep}{2.5pt}\renewcommand{\arraystretch}{0.94}
  \begin{tabular}{@{}p{0.075\textwidth}p{0.15\textwidth}p{0.075\textwidth}p{0.075\textwidth}p{0.19\textwidth}p{0.195\textwidth}p{0.08\textwidth}p{0.06\textwidth}@{}}
    \toprule
    Analysis & Outcome & Case type & Holm family & Estimand or contrast & Estimate [95\% CI] & $p^{\text{unadjusted}}$ & $p^{\text{Holm}}$ \\
    \midrule
    Alignment & Candidate selection, rank & Clear & F29 & Overview slope & OR $6.23$ [$3.93$, $9.87$] & $<.001$ & $<.001$ \\
    Alignment & Candidate selection, rank & Clear & F29 & Mandatory slope & OR $3.72$ [$2.50$, $5.54$] & $<.001$ & $<.001$ \\
    Alignment & Candidate selection, rank & Clear & F29 & Optional slope & OR $5.41$ [$3.51$, $8.33$] & $<.001$ & $<.001$ \\
    Alignment & Candidate selection, rank & Ambiguous & F30 & Overview slope & OR $1.57$ [$1.09$, $2.26$] & $.016$ & $.047$ \\
    Alignment & Candidate selection, rank & Ambiguous & F30 & Mandatory slope & OR $1.36$ [$0.94$, $1.96$] & $.099$ & $.099$ \\
    Alignment & Candidate selection, rank & Ambiguous & F30 & Optional slope & OR $1.46$ [$1.01$, $2.11$] & $.043$ & $.085$ \\
    Alignment & Candidate selection, rank & Absent@5 & F31 & Overview slope & OR $1.59$ [$1.11$, $2.28$] & $.012$ & $.035$ \\
    Alignment & Candidate selection, rank & Absent@5 & F31 & Mandatory slope & OR $1.38$ [$0.96$, $1.98$] & $.080$ & $.080$ \\
    Alignment & Candidate selection, rank & Absent@5 & F31 & Optional slope & OR $1.56$ [$1.08$, $2.24$] & $.017$ & $.035$ \\
    \addlinespace[0.3em]
    Alignment & Candidate selection, score & Clear & F32 & Overview slope & OR $10.39$ [$7.32$, $14.74$] & $<.001$ & $<.001$ \\
    Alignment & Candidate selection, score & Clear & F32 & Mandatory slope & OR $6.18$ [$4.67$, $8.19$] & $<.001$ & $<.001$ \\
    Alignment & Candidate selection, score & Clear & F32 & Optional slope & OR $9.56$ [$6.84$, $13.36$] & $<.001$ & $<.001$ \\
    Alignment & Candidate selection, score & Ambiguous & F33 & Overview slope & OR $1.99$ [$1.19$, $3.34$] & $.009$ & $.026$ \\
    Alignment & Candidate selection, score & Ambiguous & F33 & Mandatory slope & OR $1.72$ [$1.03$, $2.88$] & $.038$ & $.038$ \\
    Alignment & Candidate selection, score & Ambiguous & F33 & Optional slope & OR $1.89$ [$1.12$, $3.17$] & $.016$ & $.033$ \\
    Alignment & Candidate selection, score & Absent@5 & F34 & Overview slope & OR $2.45$ [$1.23$, $4.88$] & $.010$ & $.031$ \\
    Alignment & Candidate selection, score & Absent@5 & F34 & Mandatory slope & OR $1.90$ [$0.95$, $3.78$] & $.068$ & $.068$ \\
    Alignment & Candidate selection, score & Absent@5 & F34 & Optional slope & OR $2.25$ [$1.13$, $4.50$] & $.022$ & $.044$ \\
    \addlinespace[0.3em]
    Alignment & Screening retention, score & Ambiguous & F35 & Optional $/$ Overview slopes & ROR $0.98$ [$0.74$, $1.29$] & $.863$ & $.863$ \\
    Alignment & Screening retention, score & Ambiguous & F35 & Mandatory $/$ Overview slopes & ROR $1.23$ [$0.93$, $1.63$] & $.142$ & $.326$ \\
    Alignment & Screening retention, score & Ambiguous & F35 & Mandatory $/$ Optional slopes & ROR $1.26$ [$0.95$, $1.68$] & $.109$ & $.326$ \\
    Alignment & Screening retention, score & Absent@5 & F36 & Optional $/$ Overview slopes & ROR $0.90$ [$0.63$, $1.27$] & $.545$ & $1.000$ \\
    Alignment & Screening retention, score & Absent@5 & F36 & Mandatory $/$ Overview slopes & ROR $1.02$ [$0.72$, $1.44$] & $.917$ & $1.000$ \\
    Alignment & Screening retention, score & Absent@5 & F36 & Mandatory $/$ Optional slopes & ROR $1.13$ [$0.79$, $1.62$] & $.487$ & $1.000$ \\
    \addlinespace[0.3em]
    Alignment & Distractor selection, rank & Ambiguous & F37 & Overview slope & OR $1.49$ [$1.15$, $1.92$] & $.003$ & $.008$ \\
    Alignment & Distractor selection, rank & Ambiguous & F37 & Mandatory slope & OR $1.32$ [$1.03$, $1.71$] & $.031$ & $.036$ \\
    Alignment & Distractor selection, rank & Ambiguous & F37 & Optional slope & OR $1.37$ [$1.05$, $1.77$] & $.018$ & $.036$ \\
    Alignment & Distractor selection, rank & Absent@5 & F38 & Overview slope & OR $1.56$ [$1.24$, $1.97$] & $<.001$ & $<.001$ \\
    Alignment & Distractor selection, rank & Absent@5 & F38 & Mandatory slope & OR $1.36$ [$1.07$, $1.71$] & $.011$ & $.011$ \\
    Alignment & Distractor selection, rank & Absent@5 & F38 & Optional slope & OR $1.53$ [$1.21$, $1.94$] & $<.001$ & $<.001$ \\
    \addlinespace[0.3em]
    Alignment & Distractor selection, rank & Ambiguous & F39 & Optional $/$ Overview slopes & ROR $0.92$ [$0.78$, $1.09$] & $.325$ & $.651$ \\
    Alignment & Distractor selection, rank & Ambiguous & F39 & Mandatory $/$ Overview slopes & ROR $0.89$ [$0.76$, $1.05$] & $.166$ & $.498$ \\
    Alignment & Distractor selection, rank & Ambiguous & F39 & Mandatory $/$ Optional slopes & ROR $0.97$ [$0.82$, $1.14$] & $.710$ & $.710$ \\
    Alignment & Distractor selection, rank & Absent@5 & F40 & Optional $/$ Overview slopes & ROR $0.98$ [$0.84$, $1.14$] & $.779$ & $.779$ \\
    Alignment & Distractor selection, rank & Absent@5 & F40 & Mandatory $/$ Overview slopes & ROR $0.87$ [$0.75$, $1.00$] & $.056$ & $.168$ \\
    Alignment & Distractor selection, rank & Absent@5 & F40 & Mandatory $/$ Optional slopes & ROR $0.89$ [$0.76$, $1.03$] & $.113$ & $.227$ \\
    \bottomrule
  \end{tabular}}
\end{table*}

\begin{table*}[t]
  \centering
  \scriptsize
  \caption{Unified statistical reference, Part V: Mean-confidence condition contrasts, correctness gaps, and optional-coverage associations. Differences are on the original $0$--$100$ scale.}
  \Description{An eight-column table reports confidence contrasts on the original 0-to-100 scale. Columns identify analysis, outcome, case type, Holm-family identifier, estimand or contrast, estimate with a pointwise 95-percent confidence interval, unadjusted p-value, and Holm-adjusted p-value. Three rows report all pairwise interface comparisons of mean confidence in Absent@5 cases. Nine rows report correct-minus-incorrect mean-confidence gaps within each interface condition and case type. Nine rows compare correct-minus-incorrect mean-confidence gaps between interfaces, separately within each case type. Nine further rows compare mean confidence among no, partial, and full inspection coverage within Optional Inspection across all three case types. Estimates are differences in confidence points.}
  \label{tab:statistical-reference-confidence}
  {\setlength{\tabcolsep}{2.5pt}\renewcommand{\arraystretch}{0.94}
  \begin{tabular}{@{}p{0.075\textwidth}p{0.15\textwidth}p{0.075\textwidth}p{0.075\textwidth}p{0.19\textwidth}p{0.195\textwidth}p{0.08\textwidth}p{0.06\textwidth}@{}}
    \toprule
    Analysis & Outcome & Case type & Holm family & Estimand or contrast & Estimate [95\% CI] & $p^{\text{unadjusted}}$ & $p^{\text{Holm}}$ \\
    \midrule
    Confidence & Mean confidence & Absent@5 & F41 & Optional $-$ Overview & $-0.53$ [$-4.52$, $+3.45$] & $.793$ & $.793$ \\
    Confidence & Mean confidence & Absent@5 & F41 & Mandatory $-$ Overview & $+5.88$ [$+1.90$, $+9.86$] & $.004$ & $.008$ \\
    Confidence & Mean confidence & Absent@5 & F41 & Mandatory $-$ Optional & $+6.41$ [$+2.43$, $+10.40$] & $.002$ & $.005$ \\
    \addlinespace[0.3em]
    Confidence & Correctness gap & Clear & F42 & Overview & $+27.99$ [$+16.67$, $+39.30$] & $<.001$ & $<.001$ \\
    Confidence & Correctness gap & Clear & F42 & Mandatory & $+22.24$ [$+14.76$, $+29.73$] & $<.001$ & $<.001$ \\
    Confidence & Correctness gap & Clear & F42 & Optional & $+8.55$ [$-3.13$, $+20.24$] & $.151$ & $.151$ \\
    Confidence & Correctness gap & Ambiguous & F43 & Overview & $+4.93$ [$-0.04$, $+9.90$] & $.052$ & $.156$ \\
    Confidence & Correctness gap & Ambiguous & F43 & Mandatory & $+2.38$ [$-3.80$, $+8.55$] & $.451$ & $.451$ \\
    Confidence & Correctness gap & Ambiguous & F43 & Optional & $-3.56$ [$-9.06$, $+1.94$] & $.204$ & $.409$ \\
    Confidence & Correctness gap & Absent@5 & F44 & Overview & $+7.28$ [$+1.59$, $+12.96$] & $.012$ & $.012$ \\
    Confidence & Correctness gap & Absent@5 & F44 & Mandatory & $+7.22$ [$+2.28$, $+12.17$] & $.004$ & $.009$ \\
    Confidence & Correctness gap & Absent@5 & F44 & Optional & $+7.05$ [$+2.39$, $+11.72$] & $.003$ & $.009$ \\
    \addlinespace[0.3em]
    Confidence & Difference in correctness gaps & Clear & F45 & Optional $-$ Overview & $-19.44$ [$-35.68$, $-3.19$] & $.019$ & $.057$ \\
    Confidence & Difference in correctness gaps & Clear & F45 & Mandatory $-$ Overview & $-5.75$ [$-19.31$, $+7.82$] & $.407$ & $.407$ \\
    Confidence & Difference in correctness gaps & Clear & F45 & Mandatory $-$ Optional & $+13.69$ [$-0.19$, $+27.57$] & $.053$ & $.106$ \\
    Confidence & Difference in correctness gaps & Ambiguous & F46 & Optional $-$ Overview & $-8.49$ [$-15.75$, $-1.23$] & $.022$ & $.066$ \\
    Confidence & Difference in correctness gaps & Ambiguous & F46 & Mandatory $-$ Overview & $-2.55$ [$-10.35$, $+5.24$] & $.521$ & $.521$ \\
    Confidence & Difference in correctness gaps & Ambiguous & F46 & Mandatory $-$ Optional & $+5.94$ [$-2.12$, $+13.99$] & $.149$ & $.297$ \\
    Confidence & Difference in correctness gaps & Absent@5 & F47 & Optional $-$ Overview & $-0.22$ [$-7.55$, $+7.11$] & $.953$ & $1.000$ \\
    Confidence & Difference in correctness gaps & Absent@5 & F47 & Mandatory $-$ Overview & $-0.06$ [$-7.58$, $+7.47$] & $.988$ & $1.000$ \\
    Confidence & Difference in correctness gaps & Absent@5 & F47 & Mandatory $-$ Optional & $+0.17$ [$-6.62$, $+6.95$] & $.962$ & $1.000$ \\
    \addlinespace[0.3em]
    Confidence & Confidence by coverage & Clear & F48 & Partial $-$ no coverage & $+0.78$ [$-4.40$, $+5.96$] & $.767$ & $1.000$ \\
    Confidence & Confidence by coverage & Clear & F48 & Full $-$ no coverage & $-1.09$ [$-6.58$, $+4.40$] & $.697$ & $1.000$ \\
    Confidence & Confidence by coverage & Clear & F48 & Full $-$ partial coverage & $-1.87$ [$-7.43$, $+3.68$] & $.509$ & $1.000$ \\
    Confidence & Confidence by coverage & Ambiguous & F49 & Partial $-$ no coverage & $-3.73$ [$-9.31$, $+1.85$] & $.191$ & $.387$ \\
    Confidence & Confidence by coverage & Ambiguous & F49 & Full $-$ no coverage & $-4.28$ [$-9.80$, $+1.24$] & $.129$ & $.387$ \\
    Confidence & Confidence by coverage & Ambiguous & F49 & Full $-$ partial coverage & $-0.55$ [$-5.73$, $+4.63$] & $.835$ & $.835$ \\
    Confidence & Confidence by coverage & Absent@5 & F50 & Partial $-$ no coverage & $-1.71$ [$-7.30$, $+3.89$] & $.550$ & $1.000$ \\
    Confidence & Confidence by coverage & Absent@5 & F50 & Full $-$ no coverage & $+0.25$ [$-5.39$, $+5.89$] & $.930$ & $1.000$ \\
    Confidence & Confidence by coverage & Absent@5 & F50 & Full $-$ partial coverage & $+1.96$ [$-3.11$, $+7.02$] & $.448$ & $1.000$ \\
    \bottomrule
  \end{tabular}}
\end{table*}
\clearpage

\begin{figure*}[t]
  \centering
  \includegraphics[width=0.8\linewidth]{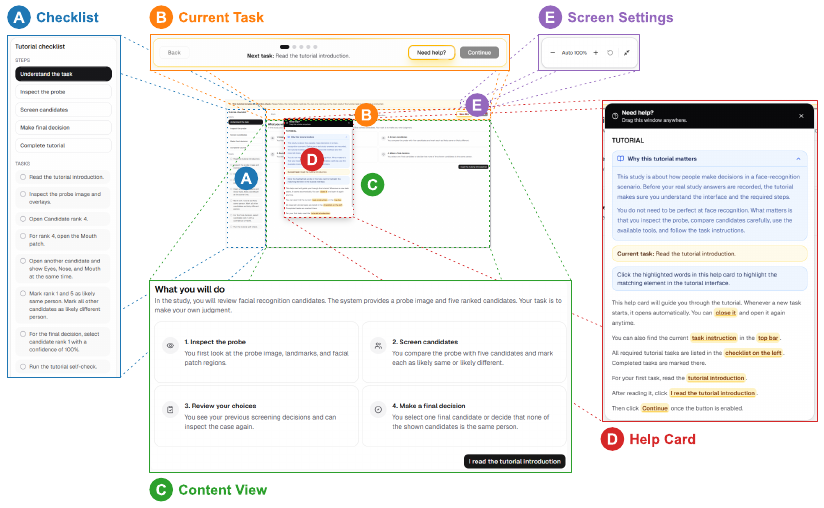}
  \caption{Interface for the guided tutorial. The tutorial reuses the study components described in Section~\ref{sec:interface} inside an instructional frame. Region~A is a checklist exposing the required steps and completed tasks. Region~B is a current-task bar controlling the guided sequence. Region~C presents the same probe-intake, screening, and review components used in the study. Region~D explains why the task matters, identifies the current action, and highlights the relevant control. Region~E contains the same screen settings used to preserve the viewport-stable layout.}
  \Description{An annotated tutorial interface has a reduced full-screen view in the center and five enlarged regions connected by colored dotted lines. Blue Region A at left is a checklist with five tutorial stages and task-level completion circles. Visible tasks include reading the introduction, inspecting the probe and overlays, opening candidate and facial-region views, entering screening decisions, making a final decision, setting confidence to 100 percent, and running the tutorial self-check. Orange Region B across the top contains a Back button, progress dots, the current next-task instruction, Need help, and a disabled Continue button. Green Region C at lower center introduces four study activities in separate cards: Inspect the probe, screen candidates, review previous choices, and make a final decision. Red Region D at right is an open draggable help card explaining why the tutorial matters, identifying the current task, linking highlighted phrases to interface elements, and listing sequential instructions. Purple Region E shows automatic 100-percent scaling, zoom, reset, and fullscreen controls.}
  \label{fig:study-interface-tutorial-overview}
\end{figure*}

\begin{figure*}[t]
  \centering
  \includegraphics[width=\linewidth]{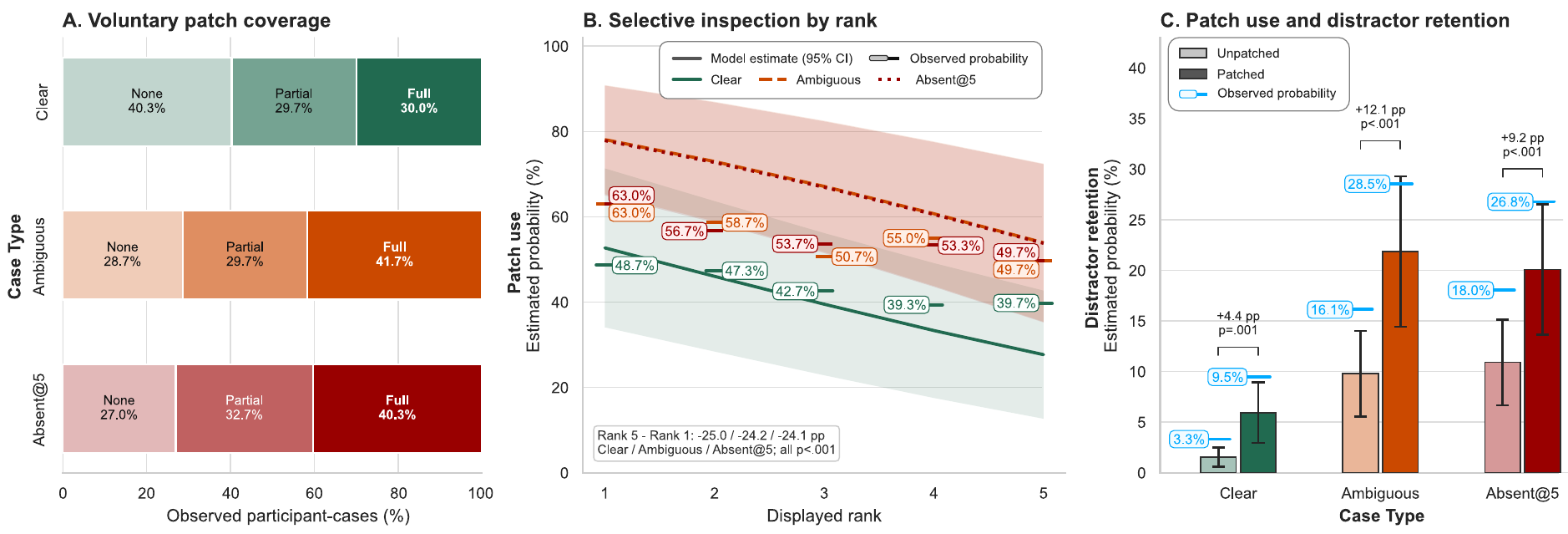}
  \caption{Use of focused inspection in the \OptionalFocusedInspectionShort{} condition. Panel A shows observed participant--case coverage (no, one-to-four, or all five patches, with $300$ cases per case type). Panel B shows model-adjusted candidate-level patch uptake by displayed rank with $95\%$ CIs and observed proportions. Panel C shows model-adjusted distractor retention for patched and unpatched candidates with $95\%$ CIs and observed proportions. Brackets report two-sided, unadjusted patched-minus-unpatched contrasts. Patch use was self-selected. Panel C is associational rather than causal.}
  \Description{Three panels describe optional focused inspection. Panel A contains one 100-percent stacked horizontal bar per case type. Clear cases have 40.3 percent no patch coverage, 29.7 percent partial coverage, and 30.0 percent full five-candidate coverage. Ambiguous cases have 28.7, 29.7, and 41.7 percent, and Absent@5 cases have 27.0, 32.7, and 40.3 percent. Panel B plots estimated patch-use probability against displayed rank. Green Clear, orange Ambiguous, and red dotted Absent@5 lines all decline from Rank 1 to Rank 5. Observed values fall from 48.7 to 39.7 percent for Clear, from 63.0 to 49.7 percent for Ambiguous, and from 63.0 to 49.7 percent for Absent@5. The annotated Rank 5 minus Rank 1 differences are minus 25.0, 24.2, and 24.1 percentage points, all with p below .001. Panel C compares estimated distractor retention for unpatched and patched candidates. Observed retention rises from 3.3 to 9.5 percent in Clear, 16.1 to 28.5 percent in Ambiguous, and 18.0 to 26.8 percent in Absent@5. Brackets report patched-minus-unpatched estimates of plus 4.4, 12.1, and 9.2 percentage points.}
  \label{fig:optional-patch-use}
\end{figure*}

\begin{figure*}[t]
  \centering
  \includegraphics[width=\linewidth]{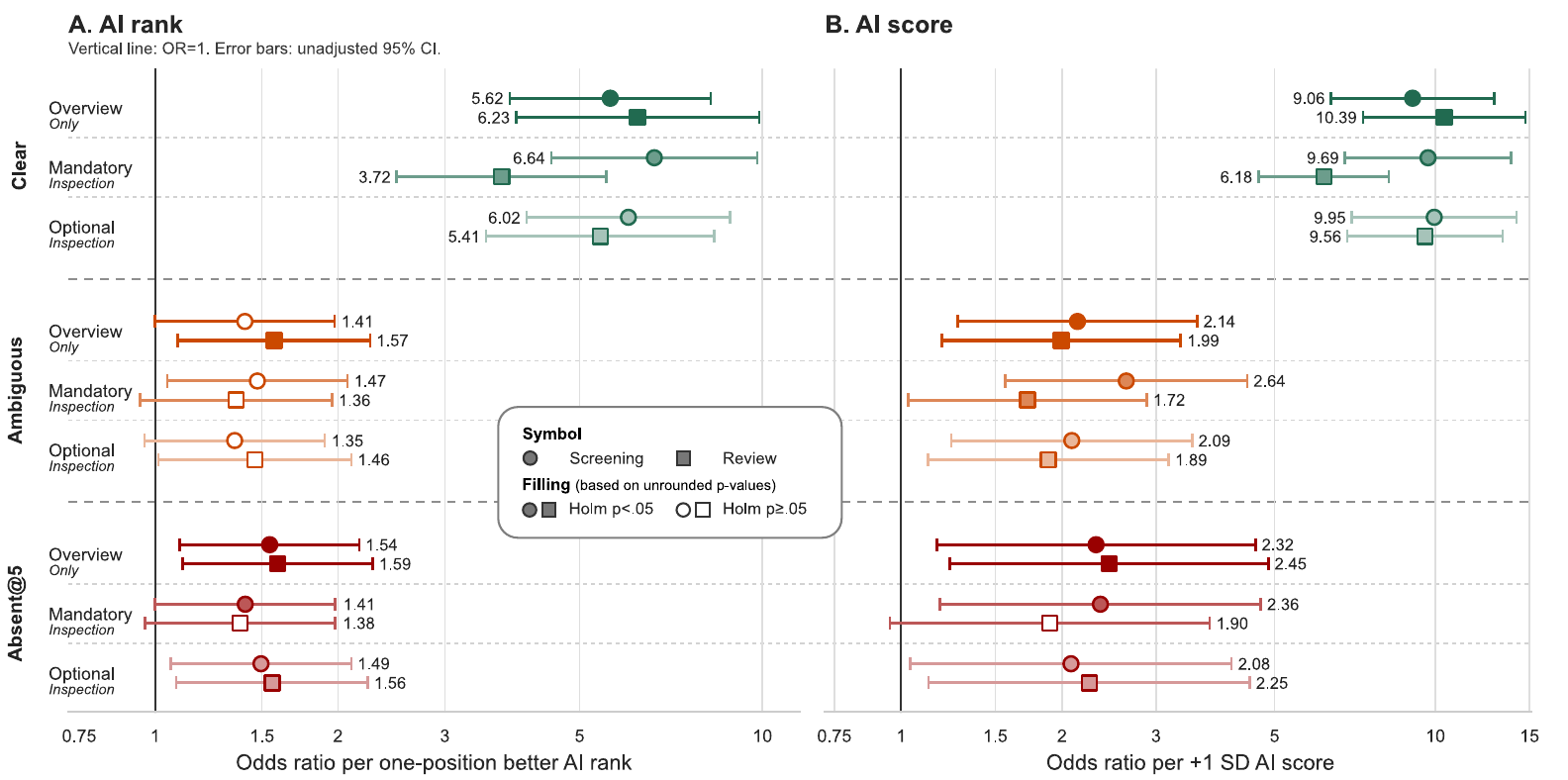}
  \caption{All-candidate alignment with AI rank and score across interface conditions and case types. Panel A reports ORs per one-position improvement in displayed AI rank. Panel B reports ORs per one-SD score increase. Circles denote \ScreeningStage{} retention and squares denote \CandidateSelection{} during \ReviewStage{}. Filled markers indicate slope tests against OR$=1$ with Holm-adjusted $p<.05$ within each model and case type. Open markers indicate $p\geq.05$. Error bars show pointwise, unadjusted $95\%$ CIs. The vertical reference line marks OR$=1$.}
  \Description{Two side-by-side forest plots show all-candidate alignment with AI rank and score on logarithmic odds-ratio axes. Rows are grouped by Clear, Ambiguous, and Absent@5 cases, each containing Overview Only, Mandatory Inspection, and Optional Inspection. Circles represent screening retention and squares represent candidate selection. Horizontal whiskers show pointwise, unadjusted 95-percent confidence intervals. Filled markers indicate Holm-adjusted slope p-values below .05 within each model and case type. Open markers indicate values at or above .05. In Clear cases, screening odds ratios range from 5.62 to 6.64 for rank and from 9.06 to 9.95 for score. Candidate-selection values range from 3.72 to 6.23 and from 6.18 to 10.39, respectively. Across the two difficult case types, screening values range from 1.35 to 1.54 for rank and from 2.08 to 2.64 for score. Candidate-selection values range from 1.36 to 1.59 and from 1.72 to 2.45, respectively.}
  \label{fig:shared-ai-prioritization}
\end{figure*}


\end{document}